\ifdefined\pdfoutput\pdfoutput=1\fi
\documentclass{article}
\usepackage{iclr2027_conference,times}

\usepackage[T1]{fontenc}
\usepackage[utf8]{inputenc}
\usepackage{microtype}
\usepackage[normalem]{ulem}
\usepackage{booktabs}
\usepackage{tabularx}
\usepackage{array}
\usepackage{multirow}
\usepackage{enumitem}
\usepackage{graphicx}
\usepackage{wrapfig}
\usepackage{xcolor}
\usepackage{caption}
\usepackage{subcaption}
\usepackage{listings}
\usepackage{tcolorbox}
\tcbuselibrary{skins}
\usepackage{amsmath,amssymb}
\usepackage{xurl}
\definecolor{hzBuilder}{HTML}{2A78D6}
\definecolor{hzReviewer}{HTML}{EB6834}
\definecolor{hzHuman}{HTML}{1BAF7A}
\definecolor{hzCommunity}{HTML}{4A3AA7}
\definecolor{hzGood}{HTML}{0CA30C}
\definecolor{hzWarning}{HTML}{FAB219}
\definecolor{hzSerious}{HTML}{EC835A}
\definecolor{hzCritical}{HTML}{D03B3B}
\definecolor{hzInk}{HTML}{0B0B0B}
\definecolor{hzInkSecondary}{HTML}{52514E}
\definecolor{hzMuted}{HTML}{898781}
\definecolor{hzAxis}{HTML}{C3C2B7}
\definecolor{hzGrid}{HTML}{E1E0D9}
\definecolor{hzWash}{HTML}{F0EFEC}
\definecolor{hzBlue}{HTML}{2A78D6}
\definecolor{hzOrange}{HTML}{EB6834}
\definecolor{hzAqua}{HTML}{1BAF7A}
\definecolor{hzYellow}{HTML}{EDA100}
\definecolor{hzMagenta}{HTML}{E87BA4}
\definecolor{hzGreen}{HTML}{008300}
\definecolor{hzViolet}{HTML}{4A3AA7}
\definecolor{hzRed}{HTML}{E34948}
\definecolor{hzSeq0}{HTML}{CDE2FB}
\definecolor{hzSeq1}{HTML}{B7D3F6}
\definecolor{hzSeq2}{HTML}{9EC5F4}
\definecolor{hzSeq3}{HTML}{86B6EF}
\definecolor{hzSeq4}{HTML}{6DA7EC}
\definecolor{hzSeq5}{HTML}{5598E7}
\definecolor{hzSeq6}{HTML}{3987E5}
\definecolor{hzSeq7}{HTML}{2A78D6}
\definecolor{hzSeq8}{HTML}{256ABF}
\definecolor{hzSeq9}{HTML}{1C5CAB}
\definecolor{hzSeq10}{HTML}{184F95}
\definecolor{hzSeq11}{HTML}{104281}
\definecolor{hzSeq12}{HTML}{0D366B}

\usepackage[colorlinks=true,citecolor=hzBuilder,linkcolor=hzViolet,urlcolor=hzViolet]{hyperref}

\DeclareRobustCommand{\xref}[2]{\hyperref[#2]{#1~\ref*{#2}}}
\DeclareRobustCommand{\secref}[1]{\hyperref[#1]{\S\ref*{#1}}}
\setlist{leftmargin=*,nosep}
\definecolor{vsBorder}{HTML}{D4D4D4}
\definecolor{vsText}{HTML}{000000}
\definecolor{vsVar}{HTML}{001080}
\definecolor{vsKeyword}{HTML}{0000FF}
\definecolor{vsControl}{HTML}{AF00DB}
\definecolor{vsType}{HTML}{267F99}
\definecolor{vsFunc}{HTML}{795E26}
\definecolor{vsString}{HTML}{A31515}
\definecolor{vsComment}{HTML}{008000}
\lstdefinestyle{vscode}{
  language=Python,
  basicstyle=\fontfamily{zi4}\selectfont\scriptsize\color{vsText},
  identifierstyle=\color{vsVar},
  keywordstyle=[1]\color{vsKeyword},
  keywordstyle=[2]\color{vsControl},
  keywordstyle=[3]\color{vsType},
  keywordstyle=[4]\color{vsFunc},
  commentstyle=\color{vsComment},
  stringstyle=\color{vsString},
  morekeywords=[1]{def,class,async,lambda,True,False,None,and,or,not,in,is},
  morekeywords=[2]{import,from,as,while,for,if,else,elif,return,await,break,continue,try,except,raise,with,yield,pass,assert},
  deletekeywords=[2]{bool,str,int},
  morekeywords=[3]{AgentCollection,Agent,EnvCollection,LocalEnv,FlowContext,FlowParams,BaseModel,
    Agents,Envs,Review,Reviewer,bool,str,int,Field},
  morekeywords=[4]{spawn,run,load,flow,print,expected_params,format,hmz,exec,budget_left,new_session,work,check},
  showstringspaces=false,
  columns=fullflexible,
  keepspaces=true,
  frame=none,
  aboveskip=0pt,
  belowskip=0pt,
  upquote=true,
  literate={*}{{\char42}}1 {-}{{-}}1,
}
\newtcolorbox{vsbox}{enhanced, frame hidden, interior hidden, borderline={0.4pt}{0pt}{vsBorder}, arc=2pt, boxsep=0pt,
  left=5pt, right=5pt, top=4pt, bottom=4pt, before skip=4pt, after skip=4pt}

\newcommand{\system}{Humanize}
\newcommand{\hmz}{\texttt{hmz}}
\newcommand{\flowname}[1]{\texttt{#1}}

\definecolor{nvGreen}{HTML}{76B900}
\definecolor{nvGreenDark}{HTML}{4E7A00}

\title{Humanize 2: Flows as Programs for\\Large-Scale Agentic Work}
\author
{
Zijian Zhang\textsuperscript{1,3},
Sihao Liu\textsuperscript{1},
Changye Li\textsuperscript{3},
Dongyun Zou\textsuperscript{2,4},
Zhengyang Zhang\textsuperscript{3} \\
\textbf{
Ruyi Xu\textsuperscript{1,2},
Xingyang Li\textsuperscript{2},
Song Bian\textsuperscript{1},
Song Han\textsuperscript{1,2},
Ligeng Zhu\textsuperscript{1}
}
\\[0.5ex]
\normalfont\small
\textsuperscript{1}NVIDIA \quad \textsuperscript{2}MIT \quad
\textsuperscript{3}Tsinghua University \quad \textsuperscript{4}Nunchux AI}
\date{}
\iclrfinalcopy  

\begin{document}
\maketitle
\ificlrfinal
  \lhead{Preprint}
\else
  \lhead{Under review as a conference paper at ICLR 2027}
\fi
\begin{abstract}
As coding agents write and verify code, programmers shift from coding implementations line
by line to programming the outer \emph{flow} that coordinates agents, sessions, and
environments. Markdown harnesses provide only soft control within one session, while ad-hoc
scripts weld workflows to specific models and CLIs. We present \system{}~2 (\hmz{}), a
Python-embedded language and runtime bringing \emph{hard control} to large-scale agentic
work. \hmz{} unifies deterministic Python procedures with unmodified coding-agent CLIs in
one call graph: flows independently control sessions, workspaces, parallelism, nested
budgets, and recovery, while agents invoke host functions and sub-flows via
\emph{reflective tools}. Decoupling flow logic from launch bindings across 14 CLIs shrinks
Humanize's original Ralph Loop with Agent Review (RLAR) from 118 files to 7 and enables
controlled \emph{flow science}. We document \emph{long-horizon deceleration} and
\emph{harness staleness}. Context resets, vendor diversity, gated parallelism, and
dynamic task graphs consistently help. \hmz{} flows achieve a 78.2\% any-medal rate
on MLE-bench, 864 cycles on Anthropic's performance take-home ($1.72\times$ faster than
the interview bar), and $4.42\times$ the throughput of stock SGLang. Quantization Design
Agents (QDA) exceed the accuracy of the best public recipe on 11 of 12 model--precision pairs
for \mbox{\$19--\$75} in agent tokens per search. Our flows solve 291 of 322 problems on Lean-Eval, produce Lean proofs for all eight tested OpenAI research problems (up to
165 concurrent agents), and generate 27 bug reports across 11 open-source projects.
\\[2pt]
\makebox[\linewidth][c]{Code: \url{https://github.com/humanfia/humanize}}
\end{abstract}

\section{Introduction}
\label{sec:intro}

In 2026, coding agents have totally transformed how we do research and engineering.
At OpenAI, a harness let Codex reproduce bugs in a browser and verify its
fixes~\citep{lopopolo2026harness}.
At Anthropic, 16 Claude agents built a C compiler in nearly 2,000
sessions~\citep{carlini2026compiler}. Stripe engineers reviewed and merged over 1,300
agent-written pull requests a week~\citep{gray2026minions}.
With no programming background, streamer xQc used \emph{vibe coding} to build a table
tennis game~\citep{rios2026pong,xqc2026pong}. These examples raise a fundamental question.\par\nobreak
{\centering
  \textcolor{nvGreen}{\textbf{\textit{When agents write the code, what do programmers program?}}}\par}

Imagine a first-year student in the Class of 2034. They view Python much as we view
assembly today. \emph{They may read and debug it but rarely write it line by line.}
For matrix multiplication, they specify $C=AB$ and ask an agent to generate Tensor Core
kernels. Their harness checks each kernel against a reference and keeps the fastest one
within tolerance. The student specifies what to compute and programs the search for an
implementation. We argue that\par\nobreak
{\centering
  \textcolor{nvGreen}{\textbf{\textit{the harness is the future programming language.}}}\par}

Programs in C, C++, and Python ultimately control CMOS transistors. Harnesses control
agents, sessions, and environments (\xref{Table}{tab:harness-language}). Both use
variables, functions, branches, and loops. In \emph{loop engineering}~\citep{lulla2026loopengineering},
the programmer decides what the agent repeats and when to stop. Adding an outer loop
improved the solve rate on the 112 tasks in LoopsBench~\citep{li2026loopsbench}.
Many harnesses express this control flow in prose.
AutoResearch~\citep{karpathy2026autoresearch}, for example,
instructs the agent to keep edits that lower validation bits per byte and revert the rest.

\begin{table}[!t]
  \centering
  \caption{\textbf{Programming computers and agents.} The flow tunes a matrix multiplication kernel.}
  \label{tab:harness-language}
  \small
  \renewcommand{\arraystretch}{1.04}
  \setlength{\tabcolsep}{4pt}
  \begin{tabularx}{\linewidth}{@{}l>{\raggedright\arraybackslash}p{0.29\linewidth}>{\raggedright\arraybackslash}X@{}}
    \toprule
    \textbf{Concept} & \textbf{Conventional Program} & \textbf{Agent-Era Program (Flow)} \\
    \midrule
    Execution unit & CMOS / Transistor & Agent call \\
    State & Variables in memory & Fastest correct kernel and its runtime \\
    Function call & Invoke a subroutine & Ask an agent for a variant or call a sub-flow \\
    Branch & \texttt{if} / \texttt{else} & Keep a variant only if correct and faster \\
    \tikz[overlay,baseline=0pt]{%
      \fill[nvGreen,fill opacity=0.22] (0,-\arraystretch\dp\strutbox)
        rectangle (\linewidth,\arraystretch\ht\strutbox);%
    }Loop & \texttt{for} / \texttt{while} & Try new variants while budget remains \\
    \multicolumn{3}{@{}c@{}}{{\color{nvGreen}\itshape a.k.a.\ loop engineering}~\citep{lulla2026loopengineering}} \\
    Concurrency & Threads or processes & Parallel agents in the same/different workspace \\
    \bottomrule
  \end{tabularx}
\end{table}

\system{}~2 lets developers specify \emph{who} does the work, \emph{what} state persists,
\emph{when} agents run in parallel, \emph{where} they run, \emph{why} a flow branches,
and \emph{how} it stops. We distinguish two types of harness.

A \emph{Markdown-level harness} provides \uline{soft control} within \uline{one session}.
In \texttt{AGENTS.md}, the student asks the agent to check each kernel before timing it.

A \emph{flow-level harness}, or \emph{flow}, uses an agent call as its unit of execution
and enforces \uline{hard control} across agents and \uline{multiple sessions}.
We focus on flows for four reasons.

\begin{itemize}[leftmargin=1.2em,itemsep=6pt]
  \item \textbf{Ultra-Long Horizon (\secref{sec:sessions-to-flows}).} A flow can sustain
  work for days by passing progress from one session to the next (\xref{Figure}{fig:levels}).
  Humanize Olympiad Agents (HOA) solved 63 of 100 Lean-Eval problems in nearly a week,
  while native \texttt{/goal} stalled at 34~\citep{zhang2026hoa}.
  \item \textbf{Performance (\secref{sec:motivation-performance}).} \flowname{Humanize::Ralph}
  gave Kernel Design Agents (KDA) a $2.47\times$ speedup vs.\ $1.65\times$ for \texttt{/goal}
  in 24 hours on a B300. Separately, \flowname{Humanize::FlameChase}
  reached $3.51\times$~\citep{zou2026kda} and a 78.2\% medal rate on MLE-bench~\citep{li2026hma}.
  With Ralph, QDA beat the best public recipe on 11 of 12 model--precision pairs using
  64 GPU-hours and \mbox{\$19--\$75} in agent tokens per search~\citep{li2026qda}.
  \item \textbf{Scalability (\secref{sec:motivation-scalability}).} Flows coordinate
  dependencies and budgets across parallel searches. Humanize Proof Agents (HPA)
  used up to 165 concurrent agents to formalize all eight OpenAI research problems
  in Lean~\citep{humanfia2026prover}.
  \item \textbf{Composability (\secref{sec:motivation-composability}).} Flows call other
  flows. Engine Design Agents (EDA) called KDA for each bottleneck and achieved
  $4.42\times$ the throughput of stock SGLang~\citep{zou2026musespark}. Humanize
  Formalization Agents (HFA) ran verification flows in parallel, yielding 27 bug
  reports across 11 open-source projects~\citep{bian2026formal}.
\end{itemize}

\begin{figure}[!b]
  \centering
  \includegraphics[width=\linewidth]{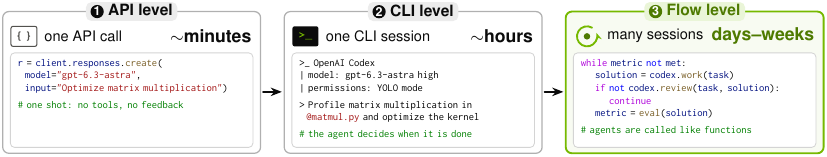}
  \caption{\textbf{Three levels of agentic work.} An API call generates a matrix kernel.
  A CLI agent can test and revise it. A flow can continue the search across sessions.}
  \label{fig:levels}
\end{figure}

We implement these patterns (\secref{sec:overview}) in \system{}~2 (\hmz{}), a Python-embedded
language and runtime (\secref{sec:flows}). Python functions and agents share one call graph.
Flows control sessions, workspaces, nested budgets, and crash recovery across 14
unmodified CLIs. Agents can call back into flows through \emph{reflective tools}.
Our \emph{flow science} experiments (\secref{sec:science}) measure \emph{harness staleness}
as models improve and isolate the effects of restarts, model alternation, and verification.
Core loops take 43--129 lines of Python (\secref{sec:cases}). Porting the Ralph Loop with
Agent Review (RLAR) to \hmz{} cut its implementation from 118 files to 7. In production,
\hmz{} coordinated 194 concurrent agents across 162 machines.

\section{Motivations and Methods}
\label{sec:overview}
\label{sec:background}

\subsection{Flows Enable \textcolor{nvGreen}{Ultra Long Horizon}}
\label{sec:sessions-to-flows}

Today's coding agents can already work continuously in real environments, but
ultra-long-horizon tasks demand a different order of autonomy. Ideally, an agent should
operate like a \textbf{senior PhD} student checking in at weekly meetings, and eventually
like an independent \mbox{\textbf{principal investigator (PI)}} whose grant-funded research
is \textbf{reviewed quarterly or annually}. A back-of-the-envelope calculation shows why no
single conversation can reach this scale. At 100~tokens/s, an agent working continuously
for one year would generate
\[
  365~\text{days} \times 86{,}400~\text{s/day} \times 100~\text{tokens/s}
  = 3{,}153{,}600{,}000~\text{tokens}.
\]
That output alone would fill a 1M-token context window $> 3{,}000$~times. No matter how
aggressively Codex or Claude Code compacts the transcript, a year-long trajectory dwarfs
any finite context limit. Sustaining work on this timescale requires carrying progress
\emph{across multiple sessions}.

\begin{figure}[!b]
  \centering
  \begin{minipage}[c]{0.40\linewidth}
    \centering
    {\small\textbf{(a)} Output tokens per response}\par
    \includegraphics[width=\linewidth]{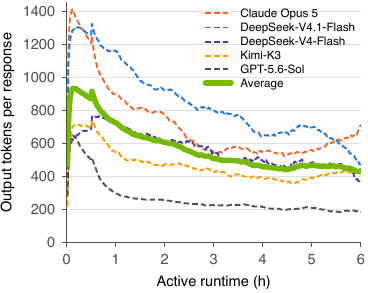}
  \end{minipage}\hfill
  \begin{minipage}[c]{0.55\linewidth}
    \centering
    {\small\textbf{(b)} Mean output tokens per response}\par
    \small
    \newcommand{\tokendrop}[1]{\,\textsubscript{\scriptsize\textcolor{red!70!black}{$-#1\%$}}}
    \renewcommand{\arraystretch}{1.20}
    \begin{tabular*}{\linewidth}{@{\extracolsep{\fill}}lrr@{}}
      \toprule
      Model & Hours 0--2 & Hours 3--5 \\
      \midrule
      Claude Opus 5 & 1,008.3 & 554.8\tokendrop{45.0} \\
      DeepSeek-V4.1-Flash & 1,137.5 & 696.1\tokendrop{38.8} \\
      GPT-5.6-Sol & 336.5 & 213.6\tokendrop{36.5} \\
      Kimi-K3 & 585.7 & 390.2\tokendrop{33.4} \\
      DeepSeek-V4-Flash & 682.2 & 479.2\tokendrop{29.8} \\
      \bottomrule
    \end{tabular*}
  \end{minipage}
  \caption{\textbf{Thinking effort decays in long \texttt{/goal} sessions.} (a)~Output tokens per
  response over six hours (30-minute sliding window). (b)~Mean output tokens per response in
  hours 0--2 vs.\ 3--5 of a single \texttt{/goal} session: all five models drop, by 29.8\% to 45.0\%.
  Data from HMA~\citep{li2026hma}.}
  \label{fig:thinking-budget}
\end{figure}

Accordingly, \system{}~2 was designed around a \emph{cross-session} architecture from day
one. Reliable handoffs are a challenge. Developers often specify handoff rules in
\texttt{AGENTS.md}, skills, and prompts, but adherence to this \emph{soft control} can
drift over time. In the student's kernel-tuning example, if an agent skips the reference
check before timing a candidate, a fast but incorrect kernel can overwrite the best valid
one. Later sessions may then spend hours optimizing a broken baseline.

Even within a single session, native loops such as
\texttt{/goal}~\citep{anthropic2026goal,openai2026goal} fail for a deeper reason:
\emph{thinking effort decays continuously over time}. Using mean output tokens per response
as a proxy for thinking effort, HMA~\citep{li2026hma} tracks five frontier models across
six-hour \texttt{/goal} sessions (\xref{Figure}{fig:thinking-budget}). Response length peaks
within the first half hour and declines steadily thereafter: from hours 0--2 to hours 3--5,
every model emits shorter responses, dropping by 29.8\% (DeepSeek-V4-Flash) to 45.0\%
(Claude Opus~5, falling from 1,008 to 555 tokens per response). As reasoning grows
shallower, later turns degrade in quality and marginal gains dry up; across eight agent
configurations on 75 MLE-bench tasks, the first five experiments per session capture 97.62\%
of total improvement on average~\citep{li2026hma}.

\begin{wrapfloat}{lstlisting}{r}{0.52\linewidth}
\begin{vsbox}
\begin{lstlisting}
prompt = "TASK ..."

while budget_left():
    s = agent.spawn()             # fresh session
    agent.run(prompt, session=s)  # one turn per round
\end{lstlisting}
\end{vsbox}
\caption{\textbf{\flowname{Humanize::Ralph}} in pseudocode.}\label{lst:ralph}
\end{wrapfloat}
This \emph{long-horizon deceleration}
explains why native \texttt{/goal} lags on extended runs (\secref{sec:thinking-budget}):
stretching a single session yields progressively weaker reasoning and diminishing returns.
Because an agent cannot reset its own context window from inside a conversation,
maintaining reasoning intensity requires external programmatic control. Our implementation
of the Ralph Loop~\citep{huntley2025ralph}, \flowname{Humanize::Ralph}, counteracts decay
through \emph{periodic restarts}: each round launches a fresh session in the same workspace
(\xref{Listing}{lst:ralph}). In HMA~\citep{li2026hma}, multi-session workflows that restart
from on-disk artifacts retain 87.3\% of their early-phase response length from hours 0--2
to hours 3--5, compared with 60.8\% for matched single-session \texttt{/goal} runs.

\begin{figure}[!ht]
  \centering
  \includegraphics[width=\linewidth]{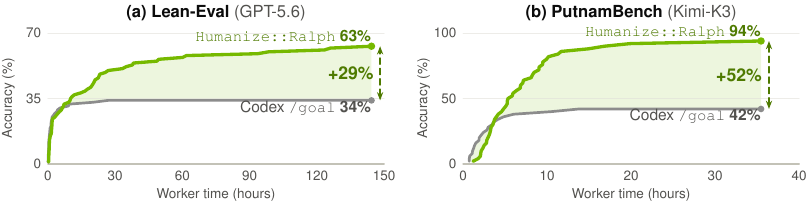}
  \caption{\textbf{Humanize Flow vs Codex Goal on Lean-Eval and PutnamBench.}
  Data from HOA~\citep{zhang2026hoa}.}
  \label{fig:hoa-progress}
\end{figure}

In Humanize Olympiad Agents (HOA)~\citep{zhang2026hoa}, a worker agent drafts or revises a
proof while an independent reviewer combines objective Lean feedback with a subjective
assessment of remaining gaps after each session to guide the next attempt. This flow, the
Ralph Loop with Agent Review (RLAR), kept solving frontier math problems on both
Lean-Eval~\citep{leanfro2026leaneval} and PutnamBench~\citep{tsoukalas2024putnambench} long
after native Codex \texttt{/goal} plateaued (\xref{Figure}{fig:hoa-progress}). On
Lean-Eval, \texttt{/goal} stalled at 34 of 100 problems after roughly 30~hours, whereas HOA
kept improving past day six to solve 63 in 150~hours (nearly a week); on the 50-problem
PutnamBench subset, HOA likewise reached 94\% versus 42\% for \texttt{/goal}.

\subsection{Flows Boost \textcolor{nvGreen}{Performance}}
\label{sec:motivation-performance}

\subsubsection{\textnormal{\flowname{Humanize::Ralph}} -- Summarize and Restart}
\label{sec:motivation-ralph}

Workflow structure sharply changes what the same model can solve. An API call yields one
answer, and a CLI session lets the model revise it within one context. By contrast, HOA
uses \flowname{Humanize::Ralph} to seed each fresh session with the prior round's summary,
reviewer feedback, and a shared wiki: when a proof fails at one lemma, the reviewer flags
the gap and the next session tries a new argument while keeping every verified Lean step.

\noindent\begin{minipage}{\linewidth}
  \captionsetup{type=figure}
  \centering
  \includegraphics[width=\linewidth]{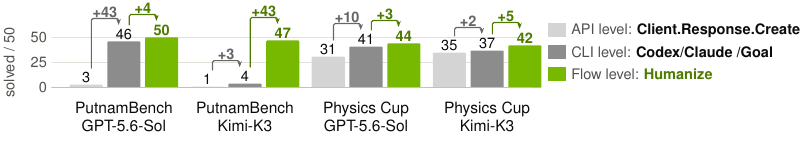}
  \caption{\textbf{Same model, sharply different outcomes.} Problems solved on 50-problem
  subsets of PutnamBench and Physics Cup. Data from HOA~\citep{zhang2026hoa}.}
  \label{fig:hoa-levels}
\end{minipage}

\xref{Figure}{fig:hoa-levels} compares these three levels on 50-problem subsets of
PutnamBench~\citep{tsoukalas2024putnambench} and Physics
Cup~\citep{taltech2025physicscup}. On PutnamBench, GPT-5.6-Sol solved 3, 46, and 50
problems at the API, CLI, and flow levels, while Kimi-K3 rose from 1 and 4 to 47:
GPT-5.6-Sol gained 43 problems moving from API to CLI, whereas Kimi-K3 gained 43 moving
from CLI to HOA. Both models likewise climbed steadily on Physics Cup ($31 \to 41 \to 44$
and $35 \to 37 \to 42$, respectively).

The same restart pattern applies to GPU kernel optimization. In Kernel Design Agents
(KDA)~\citep{zou2026kda}, \flowname{Humanize::Ralph} starts each round in a fresh session
(\xref{Listing}{lst:ralph}) from the fastest verified kernel in the workspace. Tuning the
Kimi Delta Attention~\citep{kimiteam2025kimilinear} forward pass for 24~hours on an NVIDIA
B300 with Claude Opus~5.5 reached $2.47\times$ over FlashKDA~\citep{flashkda2026}, versus
$1.65\times$ for native \texttt{/goal} (\xref{Table}{tab:kda-workflow}).

Similarly, Quantization Design Agents (QDA)~\citep{li2026qda} relied primarily on
\flowname{Humanize::Ralph} to search for post-training quantization recipes, using scores
from earlier trials after each restart to choose which techniques to combine next. Across
four reasoning models and three precisions, QDA outperformed the best public recipe on
\textbf{11 of 12 model--precision pairs}. On the 320B-parameter GLM-5.3-Flash, a 6.5-hour
search discovered an NVFP4 recipe retaining 98.3\% of FP8 accuracy, versus 96.9\% for
NVIDIA's NVFP4 checkpoint.

\subsubsection{\textnormal{\flowname{Humanize::FlameChase}} -- Alternate and Collaborate}
\label{sec:motivation-flamechase}

Even with fresh sessions, a single model can repeatedly gravitate toward the same design
family. Suppose one model has exhausted useful tile sizes for a given memory layout; a
second model may restructure the layout itself, opening a new regime where the first model
can return and tune a design it would never have explored alone.

\flowname{Humanize::FlameChase} preserves Ralph's restart policy while changing \emph{who
takes the next turn} (\xref{Listing}{lst:flame}). Two distinct models alternate under one
shared budget, each entering a fresh session with access to the same code and benchmark
results without seeing the other's conversation.

\begin{figure}[!ht]
\begin{vsbox}
\begin{lstlisting}
agents = [first, second]              # two roles bound to different models
i = 0
while budget_left():                  # one budget for both models
    s = agents[i].spawn()             # fresh context every round
    agents[i].run(prompt, session=s)  # work in the shared workspace
    i = (i+1) mod len(agents)         # advance to the next agent
\end{lstlisting}
\end{vsbox}
\captionof{lstlisting}{\textbf{\flowname{Humanize::FlameChase}.} Two models take turns refining the same solution.}\label{lst:flame}
\end{figure}

Just as a brief discussion with a labmate helps a researcher escape a local minimum after
hours of tuning, distinct models compensate for each other's blind spots. When two agents
run independently in parallel and compare only final scores, they \emph{compete} without
building on each other's discoveries. In Flame-Chase, they \emph{collaborate} sequentially:
every accepted improvement becomes the next model's starting point, sustaining progress
whenever one model stalls.

\paragraph{CUDA kernel design.}
In a separate run, Flame-Chase reached $3.51\times$ over FlashKDA on the Kimi Delta
Attention forward pass. In KDA's five-kernel B300 study~\citep{zou2026kda}, GPT-6-Astra
raised the backward pass from $5.21\times$ to $5.27\times$, and Opus~5.5 refined Astra's
kernel to $5.40\times$ next. Taking the better order lifted the five-kernel geomean from
$3.61\times$ to $3.84\times$ (+6.4\%), and Flame-Chase beat both \texttt{/goal} baselines
on A100 and H200 (\xref{Table}{tab:continuation}).

\noindent\begin{minipage}{\linewidth}
  \captionsetup{type=table}
  \centering
  \caption{\textbf{Flame-Chase on CUDA Kernels.} For five B300 kernels (left, \xref{Appendix}{app:cases},
  \xref{Table}{tab:b300-kernels}), each run starts from a 24-hour Opus~5.5 Ralph Loop checkpoint
  and continues for 12 hours without kernel skills. The last row selects the better of two
  starting orders per kernel. The right panel shows 12-hour geometric-mean speedups with
  skills on A100 and H200. Data from KDA~\citep{zou2026kda}.}
  \label{tab:continuation}
  \small
  \begin{tabular}{@{}lcc@{}}
    \toprule
    Continuation & Geomean & Gain \\
    \midrule
    Starting checkpoint & 3.61$\times$ & --- \\
    Ralph Loop, Opus 5.5 & 3.75$\times$ & +3.8\% \\
    Ralph Loop, GPT-6-Astra & 3.82$\times$ & +5.8\% \\
    Flame-Chase, best of two orders & \textbf{3.84$\times$} & \textbf{+6.4\%} \\
    \bottomrule
  \end{tabular}
  \hfill
  \begin{tabular}{@{}lcc@{}}
    \toprule
    Flow & A100 & H200 \\
    \midrule
    Claude \texttt{/goal} & 1.78$\times$ & 1.51$\times$ \\
    GPT \texttt{/goal} & 1.33$\times$ & 1.33$\times$ \\
    Flame-Chase & \textbf{2.10$\times$} & \textbf{1.60$\times$} \\
    \bottomrule
  \end{tabular}
\end{minipage}

\paragraph{Machine learning engineering.}
In Humanize MLE Agents (HMA)~\citep{li2026hma}, each model inherits its partner's training
code and validation logs, allowing it to test, for example, a new loss function directly
inside an existing pipeline. Across 75 MLE-bench tasks under an identical six-hour budget
per task, starting with Claude Opus~5 (72.4\% alone) and alternating with GPT-5.6-Sol (68.0\% alone) lifted
the three-run mean any-medal rate to 78.2\%, a 5.8-percentage-point gain over the stronger model. All five configurations
beat or match their stronger standalone model and exceed the pair mean (\xref{Table}{tab:mlebench}).

\noindent\begin{minipage}{\linewidth}
  \captionsetup{type=table}
  \centering
  \caption{\textbf{Flame-Chase on MLE-bench} (75 tasks, 6 hours each, any-medal rate in \%). The first listed model starts.
  All columns report mean $\pm$ SE over three runs. Green subscripts show percentage-point
  gains over the pair mean computed from unrounded rates. Data from \mbox{HMA~\citep{li2026hma}}.}
  \label{tab:mlebench}
  \small
  \setlength{\tabcolsep}{3pt}
  \newcommand{\medalgain}[1]{\,\textsubscript{\scriptsize\textcolor{green!60!black}{$+#1$}}}
  \begin{tabular}{@{}lccc@{}}
    \toprule
    Configuration (first $\rightarrow$ second) & First alone (\%) & Second alone (\%) & Flame-Chase (\%) \\
    \midrule
    Claude Opus 5 $\rightarrow$ GPT-5.6-Sol & $72.4\pm1.6$ & $68.0\pm1.3$ & $\mathbf{78.2}\pm0.4$\medalgain{8.0} \\
    GPT-5.6-Sol $\rightarrow$ Claude Opus 5 & $68.0\pm1.3$ & $72.4\pm1.6$ & $\mathbf{76.9}\pm1.8$\medalgain{6.7} \\
    GPT-5.6-Sol $\rightarrow$ DeepSeek-V4.1-Flash & $68.0\pm1.3$ & $61.3\pm4.1$ & $\mathbf{72.4}\pm0.4$\medalgain{7.8} \\
    GPT-5.6-Sol $\rightarrow$ Kimi-K3 & $68.0\pm1.3$ & $54.2\pm1.6$ & $\mathbf{69.8}\pm0.9$\medalgain{8.7} \\
    DeepSeek-V4.1-Flash $\rightarrow$ Kimi-K3 & $61.3\pm4.1$ & $54.2\pm1.6$ & $\mathbf{61.3}\pm0.8$\medalgain{3.6} \\
    \bottomrule
  \end{tabular}
\end{minipage}

\subsection{Flows \textcolor{nvGreen}{Scale} Massive Agents}
\label{sec:motivation-scalability}

\citet{openai2026navierstokes} reported a solution to the Navier--Stokes existence and
smoothness problem, one of the seven Millennium Prize Problems, establishing finite-time
blow-up under a smooth external force. Roughly \textbf{10,000 concurrent agents} worked in
the group that discovered the proof, generating about \textbf{130~billion output tokens} in
88~hours, plus 17~hours for Lean formalization and verification.

A back-of-the-envelope calculation shows why this scale requires agent teams and swarms:
neither a single person nor a single agent can finish in a practical timeframe
(\xref{Figure}{fig:token-time}). One person writing nonstop
at 100~tokens per minute would need about \textbf{2,472~years} for 130~billion tokens.
A single agent decoding continuously would still take \textbf{41.2~years} at 100~tokens/s,
or 8.2~years at 500~tokens/s. Worse, single-agent speed cannot scale arbitrarily: memory
bandwidth bounds decoding~\citep{pope2023inference}, while tool calls and proof checks run
serially. Generating 130~billion tokens in 88~hours requires an average aggregate rate of
\[
  \frac{130 \times 10^9~\text{tokens}}{88~\text{h} \times 3{,}600~\text{s/h}}
  \approx 410{,}000~\text{tokens/s} \gg 1{,}300~\text{tokens/s}.
\]
The swarm averaged 410,000~tokens/s, over $300\times$ the per-request rate of Databricks
FAST, the fastest public endpoint for DeepSeek V4.1 Flash 1017 (Max) at 1K input
tokens~\citep{artificialanalysis2026flash}.
At 100~tokens/s per agent, matching the aggregate rate requires roughly
\textbf{4,100 agents} decoding continuously. A swarm of 10,000 such agents can generate
130~billion tokens in 36.1~hours under ideal conditions, leaving time for tool calls, communication,
and proof verification. Compressing decades of serial work into days therefore
\textbf{makes parallel \emph{agent teams and swarms} a must}.

\begin{figure}[!ht]
  \centering
  \includegraphics[width=\linewidth]{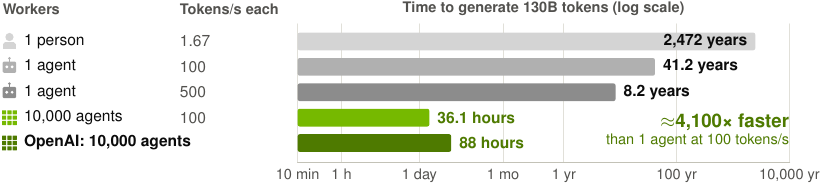}
  \caption{\textbf{Time to generate 130~billion tokens (log scale).} The first four rows assume
  continuous output. The last row shows the time to find the proof. The $4{,}100\times$ ratio
  compares 41.2~years of serial decoding with the 88-hour search. Data from \citet{openai2026navierstokes}.}
  \label{fig:token-time}
\end{figure}

This shift mirrors the evolution of computing architecture. Just as CPUs progressed from
\emph{single-core} processors to \emph{multicore} chips and then to the \emph{cloud},
agent systems are following the same path. \flowname{Humanize::Ralph} represents the
\emph{single-agent} stage, advancing one agent sequentially across fresh sessions.
\flowname{Humanize::FlameChase} corresponds to the \emph{multicore} stage, where distinct
models collaborate over a shared workspace much as CPU cores share memory. At \emph{cloud}
scale, \emph{agent teams and swarms} distribute work across machines to execute massive
tasks in parallel.

A single unproved lemma can block several branches of a proof. Agents can explore
different approaches in parallel. Once Lean verifies a proof of the lemma, each branch
can reuse it and competing attempts can stop. Coordinating hundreds of agents this way
is difficult with prompts alone. We used the \system{} programming
language to build Humanize Proof Agents (HPA)~\citep{humanfia2026prover}, a flow that
gives developers \emph{hard control} over task dependencies, parallel execution, and
the shared budget.

Concretely, HPA maintains a growing graph of Lean lemmas and their dependencies,
programmatically separating useful competition from redundant work. At each node, the flow
applies three rules to divide work, run competing attempts, and combine verified results
(\xref{Listing}{lst:hpa}).

\begin{figure}[!t]
  \centering
  \includegraphics[width=\linewidth]{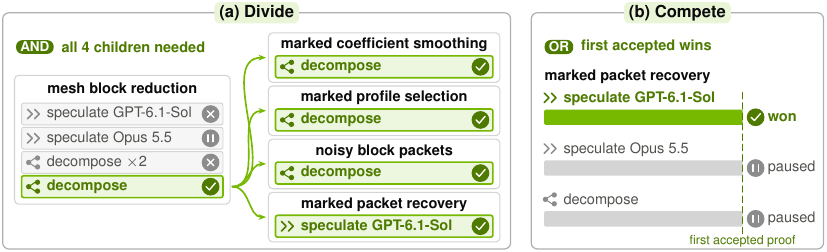}
  \caption{\textbf{Two forms of parallelism in math flows.} (a)~Divide: the accepted split of
  \emph{mesh block reduction} requires all four child proofs (AND). (b)~Compete: three attempts
  race on \emph{marked packet recovery}; the first verified proof wins and HPA pauses the rest
  (OR).}
  \label{fig:kakeya}
\end{figure}

\begin{itemize}[leftmargin=1.2em,itemsep=3pt]
  \item \textbf{Divide.} Once Lean verifies that the proposed lemmas together imply the goal,
  agents prove them in parallel. This route requires \emph{all} the lemma proofs (AND).
  \item \textbf{Compete.} While one agent looks for a split, others try to prove the goal
  directly. \emph{Either} route can succeed (OR).
  \item \textbf{Conquer.} HPA accepts the first proof Lean verifies, whether direct or
  assembled from the lemmas. It pauses competing attempts and shares verified lemmas
  across branches.
\end{itemize}

\begin{figure}[!ht]
\begin{vsbox}
\begin{lstlisting}
flow solve(lemma):
    if proof := index.lookup(lemma):                # reuse if already verified
        return proof
    candidates = [
        *[prove(lemma, m, index) for m in models],  # direct attempts (GPT, Opus)
        decompose(lemma),                           # recursive decomposition
    ]
    proof = race_first_verified(candidates)         # speculation (OR); pause rest
    index.add(lemma, proof)                         # index immediately for reuse
    return proof

flow decompose(lemma):
    children, glue = dec.split(lemma, index)        # frozen child specs + glue
    with async_audit(lemma, children, glue):        # cross-family audit; retract if bad
        proofs = parallel_all(solve, children)      # decomposition (AND)
    return assemble(glue, proofs)                   # plug in verified child proofs
\end{lstlisting}
\end{vsbox}
\captionof{lstlisting}{\textbf{HPA} combines decomposition (AND), speculation (OR), async auditing, and lemma reuse.}\label{lst:hpa}
\end{figure}

HPA produced Lean~4 proofs for \textbf{all eight} OpenAI research problems we tested
(\xref{Table}{tab:prover}). A single agent using \texttt{/goal} solved five, and HPA was
faster on four of those five. On the three problems where \texttt{/goal} timed out
after 120~hours each, HPA finished in 20.1--40.6~hours per problem with up to
\textbf{165 concurrent agents}. We treat theorem proving as a new form of engineering.
By coordinating agents as shown in \xref{Figure}{fig:kakeya}, a team of
\textbf{non-math majors} can solve frontier problems in mathematics.

\noindent\begin{minipage}{\linewidth}
  \begin{minipage}[c]{0.26\linewidth}
    \captionsetup{type=table,font=small,justification=raggedright}
    \caption{\textbf{OpenAI research problems formalized in Lean} primarily with GPT-6.1-Sol. Wall-clock hours, peak
    concurrent agents, and cost for HPA compared with one \texttt{/goal} session. F indicates no accepted proof
    within 120~hours. Data from \mbox{HPA~\citep{humanfia2026prover}}.}
    \label{tab:prover}
  \end{minipage}\hfill
  \begin{minipage}[c]{0.71\linewidth}
    \small
    \setlength{\tabcolsep}{3.5pt}
    \begin{tabularx}{\linewidth}{@{}>{\raggedright\arraybackslash}Xrrrr@{}}
      \toprule
      Problem & HPA (h) & Peak agents & Cost (\$) & \texttt{/goal} (h) \\
      \midrule
      074 Kakeya in 4D & 40.6 & 141 & 13,158 & F \\
      078 Bochner--Riesz & 20.1 & 105 & 5,846 & F \\
      304 Hilbert--Smith & 21.1 & 165 & 5,472 & F \\
      101 Isotropic constant & 8.6 & 31 & 1,384 & 19.3 \\
      377 Infinity-harmonic & 1.9 & 49 & 375 & 10.2 \\
      259 Fixed price & 4.1 & 21 & 211 & 8.9 \\
      284 Quartic query separation & 3.9 & 20 & 211 & 6.8 \\
      332 Markov cotype of $\ell_1$ & 0.5 & 3 & 5.4 & 0.4 \\
      \midrule
      All 8 problems & 100.7 & --- & 26.7K & $>$405.5 \\
      \bottomrule
    \end{tabularx}
  \end{minipage}
\end{minipage}

\subsection{Flows \textcolor{nvGreen}{Compose} Flows}
\label{sec:motivation-composability}

Like functions and libraries in conventional programming, flows should be \emph{modular
and reusable}. A core feature of \hmz{} is that \textbf{flows can call other flows}.
For example, the student in \secref{sec:intro} can write a \texttt{tune} flow that asks a
coding agent to generate matrix multiplication kernels for one shape $(M,N,K)$ and
returns the fastest kernel that matches a reference. A \texttt{build\_library} flow calls
\texttt{tune} for each expected shape, then asks a profiling agent to measure end-to-end
performance.

\paragraph{Engine Design Agents (EDA).}
EDA profiles a serving engine and calls the Kernel Design Agents (KDA) flow to tune
the operator limiting throughput (\xref{Listing}{lst:compose}). EDA installs the fastest
correct kernel and profiles again, since the bottleneck may have shifted.
We used this flow to tune mixture-of-experts and attention kernels and won
\href{https://openkernelchallenge.dev/leaderboard}{\textbf{first place}}
in the Serving track of the Muse Spark Open Kernel Challenge. On eight H200 GPUs,
our entry delivered $4.42\times$ the throughput of stock SGLang
(median of three held-out runs)~\citep{zou2026musespark}. The end-to-end API token cost
was roughly \textbf{\$20K}, cheaper than a software development engineer, while the
first-place prize was \textbf{\$50K plus an H200 GPU}.

\begin{figure}[!ht]
\begin{vsbox}
\begin{lstlisting}
flow EDA(engine, workload):
    while budget_left():
        op = next_bottleneck(profile(engine, workload))
        if op is None: break
        kernel = KDA(op)                                 # flow -> flow
        engine.install(op, kernel)
    return engine

flow KDA(op):
    kernels = builder.run("Optimize this operator", op)  # flow -> agent
    return fastest_correct(op, [op.kernel] + kernels)
\end{lstlisting}
\end{vsbox}
\captionof{lstlisting}{\textbf{Engine Design Agents (EDA).}
The outer flow calls KDA for each bottleneck.}\label{lst:compose}
\end{figure}

\paragraph{Humanize Formalization Agents (HFA).}
HFA calls RLAR in parallel across modules (\xref{Listing}{lst:hfa}). Each worker writes a
formal specification, checks a model against it, and tests counterexamples on the code.
A reviewer checks the assumptions and results. In 15 days, HFA produced
\textbf{27 bug reports across 11 open-source projects}. Maintainers have
\textbf{merged 22 of the 27 resulting pull requests} (\xref{Table}{tab:hfa-bugs}
in \xref{Appendix}{app:hfa}). For example,
cuDF Spark silently dropped two of four rows when it split a batch to retry a window
query~\mbox{\citep{bian2026formal}}.

\begin{figure}[!ht]
\begin{vsbox}
\begin{lstlisting}
flow HFA(project):
    return parallel_map(RLAR, project.modules)           # flow -> flow

flow RLAR(module, feedback=""):
    while budget_left():
        spec, model = worker.formalize(module, feedback)
        results = replay_on_code(module, find_counterexamples(model, spec))
        review = reviewer.check(module, spec, model, results)
        if review.done: return results.failures
        feedback = review.notes
\end{lstlisting}
\end{vsbox}
\captionof{lstlisting}{\textbf{Humanize Formalization Agents (HFA).}
Each RLAR flow checks one module.}\label{lst:hfa}
\end{figure}

\section{The Humanize Flow System}
\label{sec:flows}

In the \system{} Flow System (\hmz{}), developers write Python programs to decide when
agents run, what they share, and how to check their work (\xref{Figure}{fig:flow-system}). Consider a builder agent
adding \texttt{--dry-run} to a cleanup command. A dry run should list the files it would
delete and leave them intact. The developer requires a review before release. The
builder may want advice earlier about how \texttt{--dry-run} should interact with
\texttt{--force}. One review flow serves both purposes.

\subsection{Combining program rules with agent judgment}
\label{sec:unified}
\label{sec:flow-def}
\label{sec:callbacks}
\label{sec:composition}

A flow calls an agent much as it calls a function. In our example, a
\emph{deterministic procedure} checks a rule in Python by comparing the files before
and after a dry run. A \emph{cognitive procedure} asks a reviewer agent to look for
cases the test missed. The reviewer might notice that the test never exercises
the branch that handles \texttt{--force}.

\begin{figure}[!t]
  \centering
  \includegraphics[width=\linewidth]{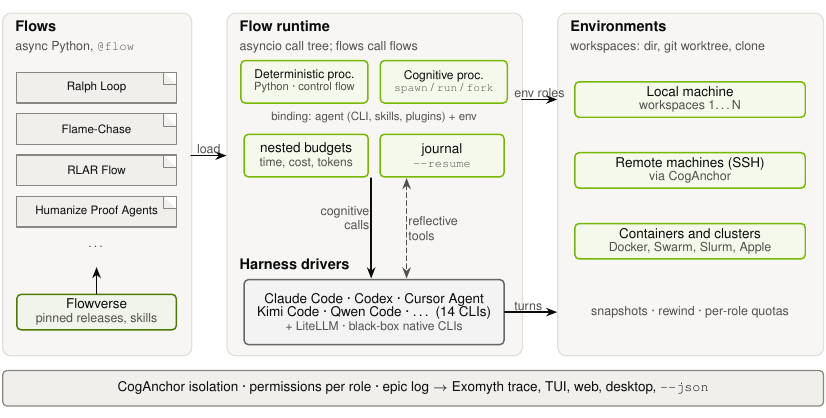}
  \caption{\textbf{Architecture of the Humanize Flow System.} A Python flow (left) calls
  functions, agents, and other flows. The runtime (center) uses harness drivers to run each
  agent turn in the selected environment (right). Reflective tools let agents call back
  into the flow. The runtime enforces nested budgets and records progress in a journal
  so interrupted runs can resume.}
  \label{fig:flow-system}
\end{figure}

The release flow calls the review flow on every submitted patch. It requires both
a passing test and the reviewer's approval. To make the same review available
during editing, the developer exposes a \emph{reflective tool} (as an MCP tool or a
CLI command) backed by a function in the running flow. When the builder calls this
tool, it gets the review back in the same turn and can revise the patch immediately.

These calls can nest. If the reviewer suspects a conflict between flags, it can use
another reflective tool to launch a flow that tests combinations in parallel.

\subsection{Choosing what agents share}
\label{sec:primitives}

A \emph{session} holds a conversation. A \emph{workspace} holds the files. A flow
chooses them independently for each turn. To get a second opinion on the patch,
the developer gives the reviewer a fresh session in the builder's workspace.
The reviewer sees the edits without inheriting the builder's conversation.

\flowname{Humanize::Ralph} likewise shares one workspace across fresh sessions
(\secref{sec:motivation-ralph}). When two builders try competing fixes in parallel,
each can edit a separate copy of the workspace without overwriting the other's files.

\subsection{Binding roles at launch}
\label{sec:binding}

Each agent role declares its required capabilities (such as steering, hooks, or
reflective tools) and its permission fence---write access for the builder and
read-only access for the reviewer. At launch, the user binds each agent role to a
coding-agent CLI and model, and environment roles to target workspaces. \hmz{}
checks these \emph{bindings} against the declared capabilities before any turn
runs and enforces each role's permission fence at runtime.

The flow decides when to request a review. The native coding agent decides which
files to open and which tools to use. Keeping the agent's own loop intact lets us
benefit from updates to its tools and context management (\secref{sec:staleness}). We can also switch the
reviewer from Claude Code to Codex without changing the review policy.

\subsection{Budgeting and resuming a run}
\label{sec:impl}
\label{sec:runtime}
\label{sec:contracts}
\label{sec:properties}

One execution of a flow, including all the agents and flows it calls, is an
\emph{epic}. The runtime enforces a budget for the entire epic in time, cost, or
output tokens. If the builder spends \$6 of a \$10 budget, two parallel reviewers
share the remaining \$4. The developer can set a tighter limit on either review.

Repeating the builder's turn after a crash could change an approved patch. A
resumable flow can save the revision and verdict together. On restart, it can reuse
the verdict if the revision matches or request a fresh review if the files changed.

Because sessions, workspaces, budgets, and recovery are provided by the runtime rather than
hand-coded in shell hooks, flows stay compact: the core loops---such as the Ralph Loop,
Flame-Chase, and RLAR---take 43--129 lines of Python (versus 3,762 lines across just the setup
and stop-hook scripts of the original \system{}~1 RLCR loop), and porting the full three-stage
\system{}~1 plugin (\flowname{gen-idea}, \flowname{gen-plan}, and \flowname{rlcr}) shrinks from
118 files (19,415 lines) to 7 Python files (5,525 lines; \xref{Appendix}{app:port}). All official
flows are released at \url{https://github.com/humanfia/flows} and indexed in Flowverse at
\url{https://github.com/humanfia/flowverse}.

See \xref{Appendix}{app:writing} for code, \ref{app:cli} for launch options, \ref{app:impl} for the runtime, and~\ref{app:journal} for recovery.

\section{Flow Science}
\label{sec:eval}
\label{sec:science}
\label{sec:rq3}

We call the experimental study of workflow design \emph{flow science}. We can vary the flow
while holding models, prompts, and budgets fixed. To compare models or harnesses, we keep
the flow fixed and change the launch binding (\secref{sec:binding}).

\subsection{Markdown-Level Harnesses Are Quickly ``Eaten'' by Frontier Models}
\label{sec:markdown-harnesses}
\label{sec:staleness}

In \secref{sec:intro}, the student uses \texttt{AGENTS.md} to remind the agent to check each kernel
before timing it. That reminder helps an agent that tends to skip the check. A newer model
may already run it by default. The student still needs to specify the reference implementation
and the error tolerance, even when the model no longer needs the reminder.

A custom harness can lose its lead over the native agent in a single model upgrade, even
as its own score improves. \citet{li2026hma} call this loss of relative advantage
\emph{harness staleness}. They compared three custom harnesses with native agents on
16 MLE-bench tasks. The comparison covers the entire harness, including its tools and
control loop, so it does not isolate the effect of Markdown instructions.

\noindent\begin{minipage}{\linewidth}
When ScienceFlow switched from DeepSeek-V4-Flash to DeepSeek-V4.1-Flash, its medal
rate rose from 25.0\% to 68.8\% (\xref{Table}{tab:overview-hma-deepseek}). The native DeepSeek
Harness improved faster, from 16.7\% to 77.1\%. ScienceFlow went from leading by 8.3
percentage points to trailing by 8.3 points despite having four times as long per task
(24 vs.\ 6 hours).
\par
\captionsetup{type=table,font=small}
\centering
\footnotesize
\caption{\textbf{Harness staleness on DeepSeek models (16 MLE-bench tasks).} Signed values show percentage-point differences from the official DeepSeek Harness on the same model. Data from HMA~\citep{li2026hma}.}
\label{tab:overview-hma-deepseek}
\setlength{\tabcolsep}{0pt}
\renewcommand{\arraystretch}{1.1}
\begin{tabular*}{0.95\linewidth}{@{\extracolsep{\fill}}l c r r@{}}
\toprule
\textbf{Harness} & \shortstack{\textbf{Time}\\\textbf{(h)}}
& \shortstack{\textbf{DeepSeek-V4-Flash}\\\textbf{Medals (\%)}}
& \shortstack{\textbf{DeepSeek-V4.1-Flash}\\\textbf{Medals (\%)}} \\
\midrule
DeepSeek Harness & 6 & 16.7 & \textbf{77.1} \\
ScienceFlow & 24 & \textbf{25.0}\,{\scriptsize\textcolor{green!60!black}{$+8.3$}} & \underline{68.8}\,{\scriptsize\textcolor{red!70!black}{$-8.3$}} \\
ML-Master 2.0 & 24 & 6.3\,{\scriptsize\textcolor{red!70!black}{$-10.4$}} & 37.5\,{\scriptsize\textcolor{red!70!black}{$-39.6$}} \\
MLEvolve & 12 & \underline{18.8}\,{\scriptsize\textcolor{green!60!black}{$+2.1$}} & 50.0\,{\scriptsize\textcolor{red!70!black}{$-27.1$}} \\
\bottomrule
\end{tabular*}
\end{minipage}

\noindent\begin{minipage}{\linewidth}
With the same six-hour budget for every harness, native Codex beat all three custom
harnesses on each of four GPT models (\xref{Table}{tab:overview-hma-gpt}). On GPT-6.1-Sol,
Codex earned medals on all 16 tasks. The best custom harness, ScienceFlow, earned 11.
\par
\captionsetup{type=table,font=small}
\centering
\footnotesize
\caption{\textbf{Harness staleness on GPT models (same 16 MLE-bench tasks, 6\,h each).} Signed values show percentage-point differences from native Codex on the same model. Data from HMA~\citep{li2026hma}.}
\label{tab:overview-hma-gpt}
\setlength{\tabcolsep}{0pt}
\renewcommand{\arraystretch}{1.1}
\begin{tabular*}{0.95\linewidth}{@{\extracolsep{\fill}}l r r r r@{}}
\toprule
\textbf{Harness}
& \shortstack{\textbf{GPT-5.5}\\\textbf{Medals (\%)}}
& \shortstack{\textbf{GPT-5.6-Sol}\\\textbf{Medals (\%)}}
& \shortstack{\textbf{GPT-6-Sol}\\\textbf{Medals (\%)}}
& \shortstack{\textbf{GPT-6.1-Sol}\\\textbf{Medals (\%)}} \\
\midrule
Native Codex & \textbf{50.0} & \textbf{93.8} & \textbf{87.5} & \textbf{100.0} \\
ScienceFlow & 37.5\,{\scriptsize\textcolor{red!70!black}{$-12.5$}} & \underline{68.8}\,{\scriptsize\textcolor{red!70!black}{$-25.0$}} & 50.0\,{\scriptsize\textcolor{red!70!black}{$-37.5$}} & \underline{68.8}\,{\scriptsize\textcolor{red!70!black}{$-31.3$}} \\
ML-Master 2.0 & 12.5\,{\scriptsize\textcolor{red!70!black}{$-37.5$}} & 43.8\,{\scriptsize\textcolor{red!70!black}{$-50.0$}} & 56.3\,{\scriptsize\textcolor{red!70!black}{$-31.3$}} & 37.5\,{\scriptsize\textcolor{red!70!black}{$-62.5$}} \\
MLEvolve & \underline{43.8}\,{\scriptsize\textcolor{red!70!black}{$-6.3$}} & 25.0\,{\scriptsize\textcolor{red!70!black}{$-68.8$}} & \underline{62.5}\,{\scriptsize\textcolor{red!70!black}{$-25.0$}} & 50.0\,{\scriptsize\textcolor{red!70!black}{$-50.0$}} \\
\bottomrule
\end{tabular*}
\end{minipage}

Developers who replace a native CLI's inner loop must keep up with changes to its tools
and context management. By calling the CLI as a black box, \hmz{} flows inherit these
updates (\secref{sec:unified}). For example, the RLAR Flow decides when to request
an independent review. The reviewer inspects the patch with its own tools and returns a
verdict. Changing the reviewer's launch binding (\secref{sec:binding}) lets developers
upgrade the model and tools without changing the acceptance rule.

\subsection{No Single Flow Wins: Matching Flows to Jobs}
\label{sec:three-flows}

\begin{figure}[!ht]
  \centering
  \includegraphics[width=\linewidth]{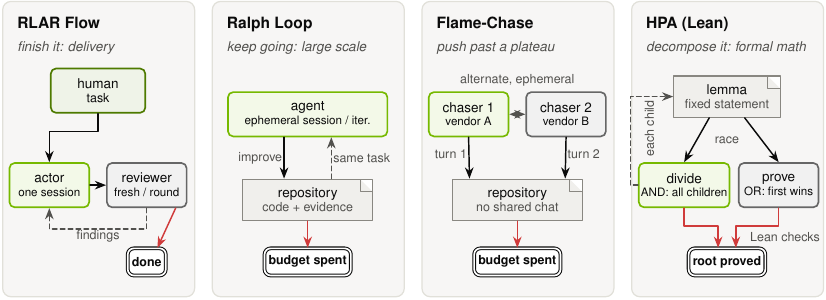}
  \caption{\textbf{Four flows, four jobs.} In the RLAR Flow, an actor keeps one session and a fresh
  reviewer checks each round for completion. The Ralph Loop keeps going: one agent repeats the task in an ephemeral
  session each iteration, and progress lives in the repository. Flame-Chase pushes the frontier: agents from
  two vendors take turns in ephemeral sessions, passing the repository and nothing else. HPA formalizes math in
  Lean: for each lemma, a split into child lemmas (all must be proved) races a direct proof (the first verified
  proof wins), and Lean checks every step up to the root.}
  \label{fig:three-flows}
\end{figure}

\begin{table}[!ht]
  \centering
  \caption{\textbf{Matching flows to tasks.} Use the Ralph Loop with Agent Review (RLAR) to finish a task,
  the Ralph Loop to keep searching, Flame-Chase to push past a plateau, or HPA to formalize a theorem in Lean.}
  \label{tab:three-flows}
  \setlength{\extrarowheight}{2pt}
  \small
  \begin{tabularx}{\linewidth}{@{}>{\raggedright\arraybackslash}p{0.13\linewidth}>{\raggedright\arraybackslash}X>{\raggedright\arraybackslash}X>{\raggedright\arraybackslash}X>{\raggedright\arraybackslash}X@{}}
    \toprule
    & \textbf{RLAR Flow}: delivery & \textbf{Ralph Loop}: large scale & \textbf{Flame-Chase}: performance & \textbf{HPA}: formal math \\
    \midrule
    Task shape & constraint satisfaction & optimization (open-ended) & optimization (past a plateau) & recursive decomposition \\
    Who works & an actor using reviewer feedback & one agent, same task every iteration & two agents from different vendors, in turns & many agents that split a lemma or prove it directly, in parallel \\
    Who judges & an independent reviewer & the repository and its metrics & the real run; the next agent re-reads the work & Lean \\
    Session policy & one persistent actor session, a fresh reviewer each round & ephemeral session per iteration & ephemeral session per turn & parallel attempts per lemma; the rest pause once one is verified \\
    Ends when & the reviewer sets \texttt{done} or the budget runs out & the budget is spent & the budget is spent & Lean verifies the root theorem \\
    Strength & blocks unsupported ``done'' claims & no context decay over days & escapes one model's local optimum & parallel work across and within lemmas; verified lemmas are shared \\
    Typical tasks & features, migrations, anything with a definition of done & long optimization with no single finish line & kernels, Kaggle, contests & Lean formalization of research theorems \\
    \bottomrule
  \end{tabularx}
\end{table}

The task determines how to judge progress and when to stop.
Software delivery is \emph{constraint satisfaction}. We seek an $x \in C$ that passes every
requirement and test. GPU kernel tuning, Kaggle competitions, and performance contests are
\emph{optimization} problems. We seek $\arg\min_x f(x)$ under a cheap verifier. Formalizing a
theorem often requires \emph{recursive decomposition} into a graph of lemmas. Even with the
same agents and tools, the flow decides who works, who judges, and when a session resets
or stops (\xref{Figure}{fig:three-flows}, \xref{Table}{tab:three-flows}).

In 45 of 118 postmortems for the original RLAR Flow, the builder claimed more than it had
delivered~\citep{liu2026humanize}. The flow requires a reviewer from another vendor to
confirm that the patch meets the plan before the builder can stop. For the student
in \secref{sec:intro}, passing the reference check means the kernel is ready for timing.
Stopping there would leave faster implementations unexplored.

For open-ended optimization, the Ralph Loop starts a fresh session from verified files
each round to counter long-session decay (\secref{sec:thinking-budget}). Flame-Chase
alternates models so that one can try a different approach when the other reaches a local
optimum (\secref{sec:studies}). Both run until the budget expires. Neither asks an independent
reviewer to verify that a patch meets every requirement in a plan.

\subsection{Long-Horizon Deceleration and Context Resets}
\label{sec:thinking-budget}

\xref{Section}{sec:sessions-to-flows} shows how output per response declines within a session.
We tested whether periodic restarts improve kernel speed under a fixed time budget
(\xref{Table}{tab:kda-workflow}). In paired single-seed runs on an NVIDIA B300, we gave each
flow 24 hours with Claude Opus~5.5 (max effort, CuTe, no skills). The Ralph Loop reached
$2.47\times$ on \texttt{kda\_forward} and $5.03\times$ on \texttt{kda\_backward}, compared
with $1.65\times$ and $4.34\times$ for native \texttt{/goal}.

We also tested a second persistent-session baseline. The Always Continue Loop sends the
task once and prompts the agent to ``continue'' on each subsequent turn. It differs from
the Stateful Ralph Loop (\secref{sec:edits}), which resends the full task each turn.
Always Continue reached $2.19\times$ and $4.55\times$, trailing the Ralph Loop on both
kernels. We saw a similar pattern on Anthropic's performance take-home with Fable~5,
where persistent sessions stalled hours earlier than flows that reset context.

\begin{table}[!ht]
  \centering
  \caption{\textbf{Ephemeral vs.\ persistent-session loops on B300 GPU kernels} (24\,h budget, single-seed paired runs with Claude Opus~5.5 max, CuTe, no skills). Higher speedup is better. Data from KDA~\citep{zou2026kda}.}
  \label{tab:kda-workflow}
  \setlength{\extrarowheight}{3pt}
  \small
  \begin{tabular}{@{}lccc@{}}
    \toprule
    Kernel task & \flowname{Humanize::Ralph} & Always Continue Loop (persistent) & \texttt{/goal} (persistent) \\
    \midrule
    \texttt{kda\_forward} & \textbf{2.47$\times$} & 2.19$\times$ & 1.65$\times$ \\
    \texttt{kda\_backward} & \textbf{5.03$\times$} & 4.55$\times$ & 4.34$\times$ \\
    \bottomrule
  \end{tabular}
\end{table}

\subsection{Diversity, Gated Parallelism, and Progressive Goals}
\label{sec:studies}
\label{sec:takehome}

\paragraph{Anthropic's performance take-home.}
The task is to minimize the clock cycles needed for a batched tree walk on a simulated
VLIW\,+\,SIMD machine~\citep{anthropic2026takehome}. \xref{Figure}{fig:ladder} traces the best
scores from a single API call (2,401 cycles) through a CLI session (1,711) and native
\texttt{/goal} (1,311). Multi-session Flame-Chase runs improved from 1,250 to 979 cycles.
A parallel variant reached 864 cycles, a $1.72\times$ speedup over the 1,487-cycle interview
bar that Claude Opus~4.5 met in 11.5 hours.

\begin{figure}[!htb]
  \centering
  \includegraphics[width=\linewidth]{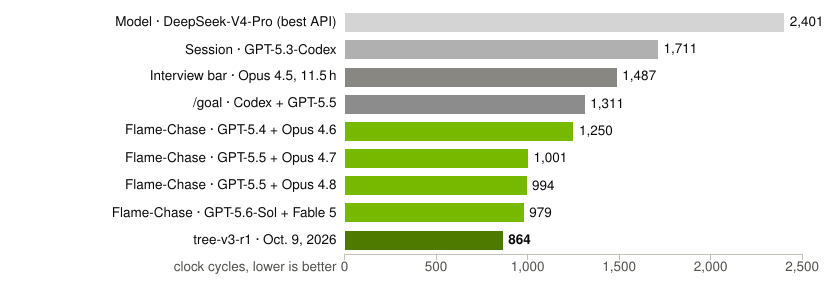}
  \caption{\textbf{Historical progression on Anthropic's performance take-home.} Lower cycle counts
  are better. On Oct.~9, 2026, \texttt{tree-v3-r1} matched the best public score of 864 cycles. \xref{Table}{tab:ladder} lists the
  plotted scores.}
  \label{fig:ladder}
\end{figure}

The historical runs differ in both model and budget. To isolate the effects of session resets
and model alternation, we compare three policies from the same checkpoints under a shared
12-hour budget (\xref{Table}{tab:aopt-cap3}). We then examine collaboration and goal schedules
in earlier single-run ablations and test whether the patterns extend to GPU
kernels and MLE-bench (\xref{Tables}{tab:continuation} and~\ref{tab:mlebench}).

\begin{table}[t]
  \centering
  \caption{\textbf{Controlled three-seed comparison and parallel tree search on Anthropic's performance take-home} (clock cycles, lower
  is better; baseline 147,734 cycles; Claude Opus~5.5 max and GPT-6-Astra max).
  At the first handoff, the Continue (C) and Reset (R) branches fork from
  the exact same boundary-000 snapshot (980 / 968 / 980 cycles) using the remaining time in the 12-hour budget, isolating
  session continuation, same-model reset, and cross-vendor alternating reset (S).
  The two parallel tree runs each use one seed.
  Data from our controlled take-home and parallel-tree experiments.}
  \label{tab:aopt-cap3}
  \small
  \begin{tabular}{@{}lcccc@{}}
    \toprule
    Flow / Policy & Seed 0 & Seed 1 & Seed 2 & Mean \\
    \midrule
    Continue, same model persistent session (C, 12\,h) & 965 & 958 & 958 & 960.3 \\
    Reset, same model ephemeral session (R, 12\,h) & 960 & 949 & 951 & 953.3 \\
    Alternating + reset, \flowname{fixed\_interrupt\_flame\_chase} (S, 12\,h) & \textbf{886} & \textbf{889} & \textbf{895} & \textbf{890.0} \\
    \midrule
    Alternating + reset (S, 48\,h extension) & 878 & 880 & 884 & 880.7 \\
    Parallel fork tree (\texttt{tree-v2}, 112 active nodes, 47.5\,h) & \multicolumn{4}{c}{868} \\
    Parallel fork tree + UCB/Critic (\texttt{tree-v3-r1}, 962 nodes, 60\,h) & \multicolumn{4}{c}{\textbf{864}} \\
    \bottomrule
  \end{tabular}
\end{table}

\paragraph{Resetting and alternating across three seeds.}
\xref{Table}{tab:aopt-cap3} directly separates persistent-session continuation (C), same-model ephemeral-session
reset (R), and cross-vendor alternating reset (S, \flowname{fixed\_interrupt\_flame\_chase} capping each turn
at 3 accepted submissions) across three replicate seeds starting from the exact same boundary-000 snapshots
under a shared 12-hour clock. Continuing the same persistent session averages 960.3 cycles; resetting the same
model into an ephemeral session improves every seed to a mean of 953.3 cycles (and across all 38 single-model handoff
boundaries, R improves on the boundary score in 30/38 cases); alternating Opus~5.5 and GPT-6-Astra with
ephemeral sessions drops the 12-hour mean sharply to 890.0 cycles (886 / 889 / 895), a 63.3-cycle gain over
same-model reset and a 70.3-cycle gain over session continuation. Extending S to 48 hours reaches 878 / 880 /
884 cycles (mean 880.7), with the first seed corresponding to the AOPT trajectory reported in
HMA~\citep{li2026hma}. Parallel fork-tree flows over \hmz{} push the frontier further to 868
(\texttt{tree-v2}) and 864 cycles (\texttt{tree-v3-r1}). These flows fork promising states and share
code through Git, with \texttt{tree-v3-r1} using UCB selection and Critic feedback to allocate parallel search.

\paragraph{Merge gates and progressive goals.}
Earlier single-run ablations with GPT-5.6-Sol and \mbox{Fable~5} isolate two further design
levers. First, \emph{parallelism needs a merge gate}: three Flame-Chase lanes
exchanging written reports reach roughly 1,005 cycles in 12 hours (barely better than one lane at
$\approx$1,012 while spending $>3\times$ the tokens, $\approx$4.9M vs.\ 1.5M), whereas merging isolated
clones into main via PR only on a measured cycle improvement reaches roughly 985 cycles. Second,
\emph{progressive goals keep long runs on track}: stepping the target forward in stages reaches roughly
1,000 cycles at lower token count ($\approx$2.3M vs.\ 3.45M), lower cost (\$325 vs.\ \$400), and shorter
runtime ($\approx$24 vs.\ 28.7 hours) than a fixed goal ($\approx$1,060 cycles).

\paragraph{Cross-domain confirmation: GPU kernels and MLE-bench.}
Our primary controlled evidence for vendor diversity comes from MLE-bench~\citep{chan2025mlebench}, where
HMA~\citep{li2026hma} runs Flame-Chase for 6 hours per task across all 75 Kaggle tasks
(\xref{Table}{tab:mlebench}). Under the same 6-hour budget and the same constituent models, all five alternating
configurations beat or match their stronger constituent alone across three-run means, gaining 3.6 to 8.7 percentage points over the pair mean and
reaching a 78.2\% any-medal rate with Claude Opus~5 and GPT-5.6-Sol (exceeding the 70.2\% 24-hour public
reference of ScienceFlow, though with different base models).

On the five B300 kernels (\xref{Table}{tab:continuation}), continuing with Opus~5.5 alone
improved geometric-mean speedup by 3.8\%. Alternating Opus and GPT-6-Astra with Opus
first gained 5.5\%, close to the 5.8\% from switching once to Astra. Astra led on three
of the five kernels. These single-seed runs support switching models when progress slows.
Selecting the better starting order for each kernel raised the gain to 6.4\% but required
two runs per kernel~\citep{zou2026kda}. On A100 and H200, Flame-Chase beat both native
\texttt{/goal} loops, combining context resets with model alternation.

\paragraph{A decision guide.}
In practice, flow selection follows four rules: (1)~if a reviewer can verify a definition of done, use the
RLAR Flow (preceded by \flowname{gen-plan} for vague specs); (2)~otherwise, if a metric improves over
days, reset context with the Ralph Loop; (3)~once one model plateaus, alternate vendors with Flame-Chase,
adding a measurement-gated merge policy on multiple machines and progressive goals when long runs drift; and
(4)~when a problem splits into sub-goals, use a dynamic DAG flow (\secref{sec:prover}).

\section{Expressiveness and Flows at Scale}
\label{sec:rq4}
\label{sec:cases}
\label{sec:rq1}
\label{sec:catalog}

We now show that \hmz{} expresses both classic loops and dynamic multi-agent workflows in tens of lines, and
runs them in production across days and hundreds of concurrent agents.

\noindent\begin{minipage}{\linewidth}
  \captionsetup{type=table}
  \centering
  \caption{\textbf{Flows written in \hmz{}.} Core loops and domain flows install from the official Flowverse. Lines count the full module of each core loop.}
  \label{tab:catalog}
  \small
  \begin{tabularx}{\linewidth}{@{}l>{\raggedright\arraybackslash}p{0.25\linewidth}>{\raggedright\arraybackslash}p{0.2\linewidth}X@{}}
    \toprule
    Flow & Agents and sessions & Ends when & Notes \\
    \midrule
    Ralph Loop & one agent, ephemeral session per iteration & budget spent & 43 lines; state lives in the repository \\
    Stateful Ralph Loop & one agent, one persistent session & budget spent & 45 lines; keeps chat history \\
    Always Continue Loop & one agent, one persistent session, ``continue'' & budget spent & first turn sends the task \\
    \texttt{/goal} wrapper & one agent, native \texttt{/goal} & agent or budget & wraps the CLI's own loop \\
    Flame-Chase & two agents in turns, ephemeral sessions & budget spent & 48 lines; resumes with the next chaser \\
    RLAR & actor in persistent session; ephemeral reviewer & reviewer sets \texttt{done} & 129 lines; typed review \\
    \midrule
    RLAR with planning & drafter; planner\,+\,analyst; builder\,+\,reviewer & reviewer says COMPLETE & 7 files (down from 118) \\
    HPA & plans, proves, compares, reviews lemmas & root lemma proved & dynamic lemma DAG (\secref{sec:prover}) \\
    Flame-Chase variants & variants of Flame-Chase & budget spent & fixed-interval hand-off, cleanup, parallel lanes, git/PR merge \\
    \bottomrule
  \end{tabularx}
\end{minipage}

\paragraph{Concise expression and dynamic flow-call-flow.}
\xref{Table}{tab:catalog} lists representative flows written in \hmz{}. Core loops take 43 to 129 lines of
Python, and porting the original RLAR Flow with its idea generation and planning stages
collapses 118 files of shell glue and hooks (including a 1,541-line setup script and a 2,221-line stop hook)
into 7 files (\xref{Appendix}{app:port}). Dynamic flow-call-flow enables both large-scale dynamic orchestration
and \emph{flow-to-build-flow}. In HPA, a running epic dynamically invokes planning and
verification sub-flows (such as the RLAR Flow in isolated worktrees) via \texttt{load()}, launching
every dependency-ready frontier node concurrently as the lemma DAG grows. More generally, because flows are
standard Python modules loaded on the fly, a flow can also draft a new flow from a natural-language
specification, validate it, and invoke it in the same runtime---demonstrating the feasibility of
flow-to-build-flow, while systematic benchmarking of automated flow synthesis remains future work.

\paragraph{Humanize Proof Agents at scale.}
\label{sec:prover}
HPA~\citep{humanfia2026prover} formalizes research mathematics in Lean~4~\citep{demoura2021lean4}
over a growing lemma DAG (\xref{Table}{tab:catalog}). It combines decomposition and competition
(\secref{sec:motivation-scalability}) with real-time search over 3.5M statements and parallel
Lean verification. The DAG controller is ordinary flow code built on dynamic
flow-call-flow, \texttt{asyncio} concurrency, and nested budgets (\xref{Appendix}{sec:concurrency}), reaching up to
194 concurrent agents across 162 machines and 1,568 vCPUs.

\xref{Table}{tab:prover} reports eight OpenAI research problems with no prior Lean formalization. Rather than
a compute-matched comparison, this deployment shows how a parallel flow expands the wall-clock capability
frontier: by scaling to 165 concurrent agents (\$26.7K total spend), the flow proves all eight problems in
100.7 cumulative wall-clock hours, whereas a single-agent \texttt{/goal} session fails three within 120 hours
and takes over 405.5 hours across the set. The 4D Kakeya proof (\xref{Figure}{fig:kakeya}) spans
1.38M lines of Lean across 10,629 files, including 0.37M lines reused from the three-dimensional
proof. Of 296 proposed lemmas, HPA accepted 241, paused work on 50, and refuted five. On
Lean-Eval~\citep{leanfro2026leaneval}, HPA solves 291 of 322 problems. In the earlier 304-problem leaderboard
snapshot reported by \citet{humanfia2026prover}, HPA ranked first with 266/304 problems solved,
ahead of AxiomProver (264/304) and GPT-5.6 (112/304). Of the 16 Lean-Eval research problems
in Table~2 of \citet{humanfia2026prover}, HPA solves all 16, whereas \texttt{/goal} solves seven.

\paragraph{Other deployments.}
\label{sec:hoa}
\label{sec:kda}
\label{sec:hma}
The same runtime supports different stopping rules (\secref{sec:three-flows}). HOA uses a
solve--review loop to check olympiad solutions. KDA and HMA keep searching until the
budget runs out, using kernel timings and validation scores, respectively, to measure
progress. \xref{Appendix}{app:cases} gives results for each deployment.

\section{Related Work}
\label{sec:related}

In Raven, the host agent chooses which tasks to delegate, and the runtime launches
workers as their dependencies are met~\citep{evermind2026raven,raven2026source}.
\xref{Table}{tab:related-comparison} uses code review to illustrate how agents and flows can each initiate calls.

\noindent\begin{minipage}{\linewidth}
  \captionsetup{type=table}
  \centering
  \caption{\textbf{Four call directions in a code review.} Each arrow points from the caller to the
  agent or flow it invokes. A system can support several directions.}
  \label{tab:related-comparison}
  \small
  \setlength{\tabcolsep}{4pt}
  \begin{tabularx}{\linewidth}{@{}l>{\raggedright\arraybackslash}X>{\raggedright\arraybackslash}p{0.46\linewidth}@{}}
    \toprule
    Direction & Example request & Representative systems \\
    \midrule
    Flow $\rightarrow$ Agent & A loop asks a reviewer to inspect each patch. &
      Ralph Loop~\citep{huntley2025ralph}\newline
      Harness-of-Harness~\citep{yan2026harnessofharness}\newline
      Raven~\citep{evermind2026raven} \\
    Agent $\rightarrow$ Agent & A builder asks a reviewer for a second opinion. &
      Raven~\citep{raven2026source}\newline
      OpenProgram~\citep{openprogram2026api} \\
    Agent $\rightarrow$ Flow & A builder invokes a procedure that runs tests and requests a review. &
      AgentSPEX~\citep{scaleml2026tools}\newline
      OpenProgram~\citep{openprogram2026api} \\
    Flow $\rightarrow$ Flow & A release flow calls that same procedure for each patch. &
      AgentSPEX~\citep{wang2026agentspex}\newline
      OpenProgram~\citep{openprogram2026api} \\
    \bottomrule
  \end{tabularx}
\end{minipage}

\paragraph{Calling agents.}
LMQL and DSPy embed model calls in programs~\citep{beurerkellner2023lmql,khattab2024dspy}.
AutoGen and LangGraph coordinate agents through conversations and
graphs~\citep{wu2024autogen,langchain2024langgraph}. The Ralph Loop starts a fresh coding
session on each iteration~\citep{huntley2025ralph}, and Harness-of-Harness assigns roles
across native coding harnesses~\citep{yan2026harnessofharness}. In \hmz{}, the caller
chooses the session and workspace independently. A reviewer can thus inspect a builder's
edits without seeing the conversation that produced them (\secref{sec:primitives}).

\paragraph{Calling flows.}
AgentSPEX lets a workflow call another workflow or expose it to an agent as a
tool~\citep{wang2026agentspex,scaleml2026tools}. LLM-as-Code describes recursive function
composition~\citep{qi2026llmascode}. Its later implementation, OpenProgram, supports
nested workflows and agent delegation~\citep{openprogram2026api}.
The original RLAR Flow in Humanize scheduled cross-vendor reviews in a fixed
loop~\citep{liu2026humanize}. In \hmz{}, a reflective tool lets an unmodified coding CLI
call back into the running flow. A builder can request feedback while editing, and the
release flow can require a final check. Both calls reuse the same review procedure and
draw on the same budget
(\secref{sec:callbacks}, \secref{sec:contracts}).

\paragraph{Execution and recovery.}
Managed Agents separates session history, harness execution, and the
sandbox~\citep{anthropic2026managed}. Temporal and Durable Functions reconstruct workflow
state from event histories~\citep{temporal2020,burckhardt2021durable}. A coding agent
also changes files on disk. To avoid applying a patch twice, \hmz{} resumes from the
saved flow state and workspace and skips completed turns (\secref{sec:runtime}).

\paragraph{Evaluating flows.}
Harness-Bench and Beyond the Model study how harness performance varies across models
and tasks~\citep{yao2026harnessbench,hu2026harnesseffects}. LoopsBench tracks progress
and regressions across related tasks~\citep{li2026loopsbench}. LoopArena holds the worker
fixed to isolate the controller's decisions~\citep{wang2026looparena}.
Under fixed time budgets, we vary when sessions restart, which model takes the next turn,
and which changes the flow keeps. We measure the effects on kernel speed, medal rates,
and simulated clock cycles (\secref{sec:science}).

\section{Conclusion}
\label{sec:conclusion}
\label{sec:limitations}

As coding agents increasingly write and verify implementation code, programming shifts from
writing instructions for transistors to writing \emph{flows} that coordinate agents,
sessions, workspaces, and verifiers. We presented \system{}~2 (\hmz{}), a Python-embedded
language and runtime that brings \emph{hard control} to large-scale agentic work. By
unifying deterministic Python procedures with 14 unmodified coding-agent CLIs in one
bidirectional call graph, decoupling role capabilities from launch bindings, and enforcing
nested budgets and crash recovery, \hmz{} shrinks Humanize's original RLAR workflow from
118 files to 7 while letting developers compose reusable sub-flows and study workflow
design systematically through \emph{flow science}. Across coding, ML engineering, GPU
kernels, serving engines, formal mathematics, and software verification, our results show
that keeping native CLI loops intact avoids \emph{harness staleness}, while programmatic
context resets, cross-vendor alternation, measurement-gated parallelism, and dynamic task
graphs consistently expand what agents can achieve, reaching 78.2\% any-medal on MLE-bench
(with all five alternating configurations beating or matching their stronger constituent alone, \xref{Table}{tab:mlebench}),
864 cycles on Anthropic's performance take-home, $4.42\times$ stock SGLang throughput,
291/322 problems solved on Lean-Eval, Lean formalizations of all eight tested OpenAI research
problems, and 27 bug reports across 11 open-source projects.

\paragraph{Limitations.}
Several limitations remain. First, some earlier ablations rely on single-seed runs
(\secref{sec:studies}), and differences in base models, time budgets, and
environments limit direct comparisons across deployments; we also leave systematic
measurement of driver overhead to future work. Second, owing to the remaining capability
gap between frontier closed-source models and open-weights models, we have not yet
conducted large-scale experiments (such as multi-day, hundred-agent runs) with
open-weights models; although smaller-scale flows already benefit open models on MLE-bench
and olympiad benchmarks, validating massive-scale orchestration on open-weights models
remains open. Third, scaling concurrency carries substantial dollar and compute cost
(formalizing the 4D Kakeya theorem peaked at 141 concurrent agents and cost \$13,158,
\xref{Table}{tab:prover}) and remains most effective in domains with objective,
cheat-resistant verifiers such as Lean compilers, unit tests, or held-out kernel judges.

\paragraph{Future work.}
Because \hmz{} flows are standard Python modules loaded dynamically at runtime, a natural
next step is systematically studying \emph{flow-to-build-flow}: enabling agents to
synthesize, test, and revise their own workflows, including distilling routine agent calls
into deterministic Python functions that pass the same checks. On the systems side, we plan
to extend cross-machine scheduling, shared artifact indexing, and adaptive budget
allocation toward cloud-scale swarms operating reliably over weeks or months.

\subsubsection*{Acknowledgments}

We thank the contributors and collaborators of \system{}~2 for the following:
\begin{itemize}[itemsep=1pt,topsep=3pt]
\item \textbf{Leadership of the agentic effort:} NVIDIA Research.
\item \textbf{Development and compute support:} the \href{https://polyarch.cs.ucla.edu/}{UCLA PolyArch Group},
\href{https://hanlab.mit.edu/}{MIT HAN Lab}, and \href{https://catalyst.cs.cmu.edu/}{CMU Catalyst}.
\item \textbf{Roadmap discussions and infrastructure support:} \mbox{\href{https://entropy-xcy.github.io/}{Ceyu Xu}}.
\item \textbf{KDA contest entry:} the HAN Lab Kernel Mafia team (\href{https://dongyunzou.github.io/}{Dongyun Zou},
\href{https://github.com/sxtyzhangzk}{Zhekai Zhang},
\href{https://ys-2020.github.io/}{Shang Yang}, \href{https://haokang-timmy.github.io/}{Hao Kang},
\href{https://muyangli.com/}{Muyang Li}, \href{https://github.com/han-cai}{Han Cai},
and \href{https://lzhu.me/}{Ligeng Zhu})~\citep{zou2026kda}.
\item \textbf{HOA, HPA, and HMA teams:} We thank all three teams for their contributions to the experiments
and results reported here~\citep{zhang2026hoa,humanfia2026prover,li2026hma}.
Special thanks go to \href{https://github.com/hongzhoulin89}{Hongzhou~Lin},
\href{https://web.math.princeton.edu/~jc1220/}{Jui-Hui Chung}, and
\href{https://menik1126.github.io/}{Jing Xiong} for collaborating with us throughout this project.
\item \textbf{External verification:} the FlashInfer team
(\href{https://github.com/Ubospica}{Yixin Dong},
\href{https://github.com/jinhongyii}{Hongyi Jin},
\href{https://expye.com/about}{Zihao Ye},
\href{https://github.com/averyhNV}{Avery Huang},
and \href{https://github.com/junrushao}{Junru Shao}),
the FlashInfer contest organizers, and the PutnamBench maintainers.
\item \textbf{Databricks:} \mbox{\href{https://yuchenjin.github.io/}{Yuchen Jin}} and
\mbox{\href{https://github.com/LeshengJin}{Lesheng Jin}}.
\item \textbf{SGLang Team:} \href{https://github.com/bbuf}{BBuf Xiaoyu Zhang} and
\href{https://zhaochenyang20.github.io/Chayenne/}{Chenyang Zhao}.
\item \textbf{Nebius:} \href{https://hitori.moe/en/}{Jiacheng Yang} and
\href{https://www.hanruiwang.com/}{Hanrui Wang}.
\item \textbf{NVIDIA:} \href{https://hzfan.github.io/}{Haozheng Fan},
\href{https://github.com/averyhNV}{Avery Huang},
\href{https://expye.com/about}{Zihao Ye}, \href{https://github.com/junrushao}{Junru Shao},
and \href{https://github.com/smoothsmooth}{Yahui Cui}.
\item \textbf{Pull requests and issue reports:} special thanks to
\mbox{\href{https://franklee.xyz/}{Shenggui Li}},
\mbox{\href{https://www.cs.cmu.edu/~dongz/}{Dong Zhou}}, and
\mbox{\href{https://www.tinystar.me/}{Zhixin Lin}}
for their substantial code contributions, and to everyone else who opened a pull request or filed an issue.
\end{itemize}

\bibliographystyle{iclr2027_conference}
\bibliography{references}

\newpage
\appendix
\section{Writing a Flow}
\label{app:writing}

A project flow lives in \texttt{.hmz/flows/<name>/} with an \texttt{hmz.toml} manifest and
\texttt{\_\_init\_\_.py}. The smallest useful flow does the work and then reviews it in the same session:

\begin{vsbox}
\begin{lstlisting}
from hmz.flows import (Agent, AgentCollection, EnvCollection,
                       FlowContext, FlowParams, LocalEnv, flow)

class Agents(AgentCollection):
    builder: Agent

class Envs(EnvCollection):
    workspace: LocalEnv

@flow(agents=Agents, envs=Envs, params=FlowParams)
async def twice(task: str, *, agents: Agents, envs: Envs,
                params: FlowParams, ctx: FlowContext) -> None:
    """Two passes: do the work, then read it back and fix what is wrong."""
    builder, workspace = agents["builder"], envs["workspace"]
    session = await builder.spawn()
    await builder.run(task, session=session, env=workspace)
    await builder.run("Review what you did; fix anything wrong.",
                      session=session, env=workspace)
\end{lstlisting}
\end{vsbox}

Project flows run under the \texttt{@local/} prefix (while installed flows run by name):
\begin{vsbox}
\begin{lstlisting}[language=bash]
hmz run -f @local/twice -a builder=claude/claude-opus-5:high -p budget.cost=5 \
    "add a --dry-run flag"
\end{lstlisting}
\end{vsbox}

A flow that calls another flow passes agents and environments by the callee's role names:
\begin{vsbox}
\begin{lstlisting}
plan = load("humanize1:gen-plan")
await plan(f"plan this first: {task}",
           agents={"planner": agents["builder"], "analyst": agents["reviewer"]},
           envs={}, params=plan.expected_params())
\end{lstlisting}
\end{vsbox}

The decorator checks the signature when the module loads. A flow must be an \texttt{async def} that takes the
task first and declares its roles, collections, parameters, and optional context by type annotation (or as
keyword arguments \texttt{agents}, \texttt{envs}, \texttt{params}, and \texttt{ctx}); params
may not use the name \texttt{budget}, which belongs to the run. The runtime resolves and checks role annotations
the first time it lists, loads, or calls the flow.

\subsection{One framework, four flows}
\label{sec:edits}

Four edits to the Ralph Loop (\xref{Listing}{lst:ralph}) illustrate how a flow chooses the
role, session, and environment for each agent call.

\paragraph{Flow 1: keep the session.}
Moving \texttt{spawn()} before the loop gives the Stateful Ralph Loop a single persistent
session across iterations (\secref{sec:thinking-budget}).

\paragraph{Flow 2: add a judge and a stop rule.}
In RLAR (\xref{Listing}{lst:rlar}), a fresh reviewer inspects the workspace and the actor's
message each round. It returns a Pydantic model with \texttt{done} and \texttt{notes} fields.
The flow checks \texttt{done} and journals the latest review for resumption.

\begin{figure}[!ht]
\begin{vsbox}
\begin{lstlisting}
s = actor.spawn()                   # the actor keeps a persistent session
feedback = ""
while budget_left():
    said = actor.run(task + feedback, session=s)
    r = reviewer.spawn()            # ephemeral reviewer every iteration
    review = reviewer.run(task + said, session=r)
    if review.done:                 # the reviewer decides "done"
        return review.notes
    feedback = review.notes         # passed to the actor word for word
\end{lstlisting}
\end{vsbox}
\captionof{lstlisting}{\textbf{Ralph Loop with Agent Review (RLAR).} The actor keeps its session across rounds.}\label{lst:rlar}
\end{figure}

\paragraph{Flow 3: alternate two roles.}
Flame-Chase (\xref{Listing}{lst:flame}) passes the repository between two roles and journals
\texttt{i} for resumption. At launch, the roles can use different vendors or the same
model twice (\secref{sec:studies}).

\paragraph{Flow 4: run lanes in parallel.}
Because flows are coroutines that call other flows, running parallel Flame-Chase lanes is an
\texttt{asyncio.gather} over calls to \flowname{flame\_chase}, each in its own workspace clone under a
nested budget. How lanes merge---reading each other's reports versus merging into main only when a real
metric improves (a \emph{merge gate})---is ordinary Python code, and the choice changes outcomes sharply (\secref{sec:studies}).

\paragraph{Two axes of state.}
Each turn can choose its session and workspace independently
(\xref{Table}{tab:axes}, \secref{sec:primitives}).

\begin{table}[!ht]
  \centering
  \small
  \caption{\textbf{Session and environment choices.} We did not evaluate forked sessions in clones.}
  \label{tab:axes}
  \begin{tabular}{@{}lll@{}}
    \toprule
    & Shared environment & Clone of the environment \\
    \midrule
    Persistent session & Stateful Ralph Loop (Flow 1) & forked session in a clone \\
    Ephemeral session & Ralph Loop, Flame-Chase (Flow 3) & parallel lanes (Flow 4) \\
    \bottomrule
  \end{tabular}
\end{table}

\paragraph{Binding and running.}
\label{sec:binding-overview}
At launch, a \emph{binding} assigns each role a CLI, model, effort level, and environment
(\secref{sec:binding}). These commands run the three examples.
\begin{vsbox}
\begin{lstlisting}[language=bash,numbers=none]
# Ralph Loop: one agent, ephemeral session every iteration
hmz run -f ralph_loop -a agent=claude/claude-fable-5-2:high -p budget.duration=24h "$(cat TASK.md)"

# RLAR: an actor in a persistent session, a fresh reviewer every round
hmz run -f rlar -a actor=claude/claude-fable-5-2:high -a reviewer=codex/gpt-6.2-astra:high \
    -p budget.cost=20 "$(cat TASK.md)"

# Flame-Chase: two vendors take turns
hmz run -f flame_chase -a first_chaser=claude/claude-fable-5-2:high \
    -a second_chaser=codex/gpt-6.2-astra:high -p budget.duration=24h "$(cat TASK.md)"
\end{lstlisting}
\end{vsbox}
When the budget expires, \texttt{hmz run --resume} can resume the run from the last saved
\texttt{ctx.state} (\xref{Appendix}{app:journal}).

\section{Command-Line Binding}
\label{app:cli}

\xref{Table}{tab:cli} lists the options of \texttt{hmz run}.

\begin{table}[!ht]
  \centering
  \caption{\textbf{\texttt{hmz run} options.}}
  \label{tab:cli}
  \small
  \begin{tabularx}{\linewidth}{@{}lX@{}}
    \toprule
    Option & Meaning \\
    \midrule
    \texttt{-f <ref>} & The flow: an installed name, a path, \texttt{@local/<id>}, \texttt{@<flowverse>/<id>}, or \texttt{git+<url>@<rev>\#<subdir>:<name>} \\
    \texttt{-a role=cli/model:effort} & Bind an agent role; repeat per role \\
    \texttt{-e role=backend@host/path} & Bind an environment role (local, SSH, Docker, Swarm, Slurm, Apple container, or custom env drivers) \\
    \texttt{-p key=value} & Set a param; \texttt{budget.duration}, \texttt{budget.cost}, \texttt{budget.output\_tokens}, and \texttt{budget.graceful.*} set the run's budget \\
    \texttt{--resume} & Pick up the newest resumable run of this flow in the workspace \\
    \texttt{--json} & Stream events as NDJSON \\
    \bottomrule
  \end{tabularx}
\end{table}

Before any agent starts, \hmz{} refuses a run if roles are missing, CLIs lack a declared capability,
machines lack declared resources, parameters do not validate, or no budget is set. A refused run
spends nothing.

\section{Flow API and Runtime}
\label{app:impl}

\subsection{Programming interface}
\label{app:api}

A flow is an asynchronous Python function decorated with \texttt{@flow}
(\xref{Appendix}{app:writing}). Its signature declares the agent roles, environments,
and parameters it needs. \xref{Table}{tab:primitives} summarizes the interface.

\begin{table}[!ht]
  \centering
  \caption{\textbf{The \texttt{hmz.flows} interface.} A role declares the operations a flow needs.
  A binding supplies an implementation at launch.}
  \label{tab:primitives}
  \small
  \setlength{\tabcolsep}{4pt}
  \begin{tabularx}{\linewidth}{@{}l>{\raggedright\arraybackslash}p{0.33\linewidth}>{\raggedright\arraybackslash}X@{}}
    \toprule
    Concept & API & Use \\
    \midrule
    Agent roles & \texttt{AgentCollection}, \texttt{Agent}, mixins, \texttt{derive} & Require capabilities and restrict access \\
    Sessions and turns & \texttt{spawn}, \texttt{run}, \texttt{fork}, \texttt{steer} & Start, continue, branch, or steer a conversation \\
    Environments & \texttt{EnvCollection}, \texttt{Env}, \texttt{LocalEnv}, mixins & Run commands, manage files, and create worktrees or snapshots \\
    Budgets & \texttt{Budget}, \texttt{Usage}, \texttt{ctx.budget} & Limit time, cost, or output tokens per run, flow call, or turn \\
    State & \texttt{ctx.state}, journal & Save progress for resumption \\
    Parameters & \texttt{FlowParams}, \texttt{-p} & Validate typed inputs at launch \\
    Calls & \texttt{load}, \texttt{await flow(\dots)} & Load and call another flow by name, path, or Git reference \\
    Hooks & \texttt{on\_stop}, \texttt{on\_pre\_tool\_use} & Respond to events during a turn \\
    Reflective tools & \texttt{tools}, \texttt{ReflectiveTool} & Let an agent call selected functions in the host flow (\secref{sec:callbacks}) \\
    Human input & \texttt{Outworlder} & Give the person at the prompt a role \\
    \bottomrule
  \end{tabularx}
\end{table}

\paragraph{Roles and bindings.}
Following Halide's separation of algorithm and schedule~\citep{ragankelley2013halide},
\hmz{} separates the flow's logic from its launch configuration. A binding combines
\texttt{cli/model:effort} with skills, connectors, and plugins. The runtime checks each
role's required capabilities and resources at launch (\xref{Appendix}{app:cli}). The flow
receives a view of each agent restricted to the declared capabilities. Calling
\texttt{derive} can further restrict permissions or remove skills. It cannot grant new
access. A flow that ignores binding metadata uses the chosen model and harness through
the outcomes of their turns.

\paragraph{Sessions and workspaces.}
\texttt{spawn} creates an empty session handle. The first \texttt{run} starts the CLI
and returns text or a typed Pydantic object. The flow can retain, fork, or drop a
session but cannot inspect its private transcript. A fork starts from the current
conversation. Each turn selects an environment independently, so a session can move
between directories. File isolation requires a separate workspace, such as a Git
worktree, a copy-on-write clone, or a scratch directory (\xref{Table}{tab:axes}).

\subsection{Nested calls and budgets}
\label{sec:concurrency}

\paragraph{Calling a flow.}
The runtime executes an epic as a tree of \texttt{asyncio} tasks.
\texttt{load(ref)} resolves a flow by name, local path, or Git reference. The caller
supplies agents and environments under the callee's role names and awaits its result.
Because the caller can choose the callee at runtime, a flow can also draft a new
flow from a task description, validate it, and call it during the same run.
This ability to construct and execute new flows supports experiments in flow-level
recursive self-improvement (\secref{sec:cases}).

\paragraph{Parallel work.}
A flow can use \texttt{asyncio.gather} or \texttt{TaskGroup} to wait for all required
subtasks (AND). It can also use \texttt{asyncio.wait} to race alternatives (OR)
and cancel the remaining tasks once a verifier accepts one result. Cancellation
propagates to nested calls. HPA combines both patterns as it discovers new lemmas
(\secref{sec:prover}).

\paragraph{Budget accounting.}
\label{sec:budgets}
The runtime applies the tightest enclosing limit to each turn. Spending on concurrent
tasks, subflows, and calls through reflective tools counts against all enclosing
cost and output-token budgets. Each deadline is bounded by the caller's deadline.
A graceful limit lets the active turn finish and save edits before the flow stops.
A hard limit interrupts the turn immediately.

\subsection{Native agents and reflective tools}
\label{sec:drivers}

\paragraph{Harness drivers.}
The runtime wraps 14 coding-agent CLIs---including Claude Code, Codex, Cursor Agent,
Antigravity, Grok Build, Kimi Code, Qwen Code, OpenCode, Pi, Devin, and DeepSeek Harness---plus
custom ACP agents (\xref{Figure}{fig:flow-system}). LiteLLM supports direct API calls. A flow can invoke an
entire native loop, such as \texttt{/goal} or Ultra mode, as one cognitive procedure.

Each driver streams events and spending and maps native features such as forking,
steering, and hooks to role capabilities. The driver reuses the user's existing
login so \hmz{} need not store API keys. Drivers support retries and failover on
rate limits or outages. We have not measured driver overhead.

\paragraph{Tool interfaces.}
A role pairs a Python callback with a Pydantic argument schema via \texttt{ReflectiveTool}.
Every harness supports the \texttt{mcp} mode (published as an MCP server over a host callback
channel, or as chat-completion functions on LiteLLM). Every CLI harness also supports the
\texttt{cli} mode via a generated wrapper on the agent's \texttt{PATH}, whose arguments are
parsed from the schema and whose standard output, standard error, and exit status are returned
to the agent.

\paragraph{Nested turns.}
The callback runs on the host flow's event loop while the agent waits for its result.
It can access flow state, invoke an agent from another vendor, or load another flow.
This nesting can repeat at any depth within the budget. To avoid a circular wait,
a callback cannot start a turn in the session waiting for its result.

\paragraph{CLI instrumentation.}
\hmz{} first uses the CLI's own hooks. For three Node-based CLIs (Kimi Code, Qwen
Code, and Pi), it can also set \texttt{NODE\_OPTIONS} to preload a module that
reports spawned processes, file reads and writes, and opened connections. These
reports arrive as pre-tool-use events after the action has occurred, so they cannot
prevent the action. For Claude Code and OpenCode, which ship as single Bun executables,
\hmz{} can patch a private copy of the bundle for one session. It checks a recorded
fingerprint before patching, preserves the byte length of each replacement, and
removes the copy afterward. If a step fails, \hmz{} logs a warning and falls back
to hooks. The installed binary stays intact.

\subsection{Execution environments and monitoring}
\label{sec:envs}
\label{sec:coganchor}

\paragraph{Isolation and remote execution.}
\hmz{} supports local machines, SSH hosts, Docker, Docker Swarm, Slurm, and Apple
containers. It checks resource quotas at launch. Flows can create workspaces and
save or restore snapshots by Git reference. \emph{CogAnchor} isolates CLI processes
and files and lets a locally authenticated CLI work on a remote GPU node or in a
container. A single static Rust binary runs as a \emph{cog} beside the CLI---fencing
each turn with Landlock, bubblewrap, or Seatbelt and supervising workspace paths and
credentials---and as an \emph{anchor} on the target host, coordinated by a controller.
CogAnchor mirrors files on demand over TLS-PSK TCP, WebRTC, or a relay, traverses NAT,
and supports EasyTier meshes.

\paragraph{Monitoring a run.}
\label{sec:exomyth}
One daemon per user on each machine hosts the runs, so closing a window leaves
them running. The terminal, web and desktop interfaces, command line, and Python
SDK can attach to the same run with the same bindings. The daemon appends events
to a log. \emph{Exomyth} displays a timeline and a flame graph of flow calls,
sessions, tool calls, and operating system processes. \texttt{hmz run --json}
streams the events as NDJSON for scripts and continuous integration.
\xref{Appendix}{app:journal} describes the journal for resuming interrupted runs.

\paragraph{Distribution.}
\label{sec:flowverse}
A \emph{Flowverse} indexes published flows in versioned repositories. The command
\texttt{hmz run -f git+https://github.com/humanfia/flows@rlar-v0.2.0\#rlar} runs RLAR directly
from a Git reference without prior installation.

\section{Resumption Journal}
\label{app:journal}
\label{sec:resume}

Systems such as Temporal and Durable Functions reconstruct control state by replaying
event histories~\citep{temporal2020,burckhardt2021durable}. In \hmz{}, each agent turn
can change files in a live repository. To avoid repeating those edits, a resumable
flow records progress in \texttt{ctx.state}. The runtime journals each write to this
map immediately (\xref{Table}{tab:journal}). Values must be JSON-serializable or
references to saved sessions.

On \texttt{hmz run --resume}, the flow starts again with its saved state and workspace.
Local Python variables start afresh. The flow uses its saved state to skip completed
steps. For example, a review loop can record the last revision it checked and the
verdict for that revision.

\begin{table}[!ht]
  \centering
  \caption{\textbf{Records in \texttt{resume.jsonl}.} State writes are flushed immediately; other records
  are batched within 0.1 seconds.}
  \label{tab:journal}
  \small
  \begin{tabularx}{\linewidth}{@{}lX@{}}
    \toprule
    Record & Content \\
    \midrule
    \texttt{call} & Call id, parent id, digest of flow ref, task, role bindings, and params; sequence number \\
    \texttt{set} / \texttt{del} & A state write or delete; a stored session is recorded as a reference to its kept copy \\
    \texttt{session} & Role, harness, model, and the CLI's own session id \\
    \texttt{tmp} & A temporary clone or scratch directory and its derivation chain \\
    \texttt{end} & Whether the call succeeded \\
    \bottomrule
  \end{tabularx}
\end{table}

A digest is a 16-byte BLAKE2b hash over the callee's canonical ref, the task, one spec per role, and the
params as JSON. On resume, a child of a resumed call matches the earlier call that has the same parent, the
same digest, and the lowest unclaimed sequence number; otherwise, it starts with empty state.

\section{Porting the RLAR Flow}
\label{app:port}

The original Humanize plugin adds a human-approved plan to the RLAR loop in
\xref{Listing}{lst:rlar}. \xref{Table}{tab:port} compares the original Claude Code plugin
(\xref{Appendix}{sec:humanize1}) with its \hmz{} implementation.

\begin{table}[!ht]
  \centering
  \caption{\textbf{The RLAR Flow with planning as a plugin and in \hmz{}.}}
  \label{tab:port}
  \small
  \begin{tabularx}{\linewidth}{@{}lXX@{}}
    \toprule
    & Claude Code plugin & \hmz{} implementation \\
    \midrule
    Files & 118: 5 commands, 14 hooks, 22 scripts, 64 prompt templates, agents, skills, config & 7 \\
    Control flow & Stop hook (2,221 lines) $\rightarrow$ shell $\rightarrow$ Codex CLI $\rightarrow$ JSON $\rightarrow$ \texttt{jq} & \texttt{while} loop in Python \\
    State & state files, environment variables, session ids & \texttt{ctx.state}, journaled \\
    Models & Claude Code builder, Codex reviewer & any CLI per role, bound at launch \\
    Stages & slash commands & \flowname{gen-idea}, \flowname{gen-plan}, and RLAR \\
    \bottomrule
  \end{tabularx}
\end{table}

\section{Deployment Details}
\label{app:cases}

We describe the four deployments in \secref{sec:cases}, including the 4D Kakeya proof in \xref{Table}{tab:prover}.

\paragraph{Science olympiads: HOA.}

Humanize Olympiad Agents (HOA)~\citep{zhang2026hoa} adds Lean verification and a curated knowledge wiki
to an RLAR-style solve--review loop. One session is not enough for olympiad problems: a plausible but
false intermediate claim contaminates the rest of a trajectory, and more reasoning cannot supply a
theorem the model does not know. On fresh 2026 contests, HOA scores 6/6 on IMO~2026 with every proof
verified in Lean, 600/600 on IOI~2026 against hidden tests, 30/30 on IPhO~2026, and 97.2/100 on
IChO~2026. It solves all 672 PutnamBench problems~\citep{tsoukalas2024putnambench}. On IMO~2026, Codex
with \texttt{/goal} solves 4 problems, whereas the same Codex inside HOA solves 6. The open Kimi-K3
reaches the same results on IMO, IPhO, and IOI, using 1.2$\times$ (IMO) to 8.3$\times$ (IPhO) the tokens
of GPT-5.6-Sol. On the first 100 Lean-Eval problems, a Codex \texttt{/goal} run plateaus at 34\% after
about 30 hours, while HOA climbs to 63\% over 150 hours.

\paragraph{GPU kernels: KDA.}

Kernel Design Agents (KDA)~\citep{zou2026kda} runs Ralph Loop and Flame-Chase flows over GPU kernel tasks,
with a curated KernelWiki, profiling skills, and an isolated judge that holds out inputs and leases one
GPU per job. Kernel tuning is optimization, and agents optimize the score rather than the kernel: every
reward hack found in one task (input-distribution overfitting, hard-coded shapes, illegal truncation)
passed the initial tests, so the judge is part of the flow. KDA placed in the top three of every
Full-Agent track of the MLSys~2026 FlashInfer contest~\citep{flashinfer2026contest}, ranked first on the
SOL-ExecBench L1 track~\citep{lin2026solexecbench} (0.7608), and has contributed 65 kernel pull requests
(62 merged) to SGLang, FlashInfer, and other projects. \xref{Table}{tab:continuation} shows the effect of
the flow choice inside KDA: switching from the Ralph Loop to Flame-Chase breaks the plateau that a single model
hits.

\begin{table}[!ht]
  \centering
  \caption{\textbf{Five B300 kernels in the left panel of \xref{Table}{tab:continuation}.}
  MLA denotes multi-head latent attention. Data from KDA~\citep{zou2026kda}.}
  \label{tab:b300-kernels}
  \small
  \begin{tabular*}{\linewidth}{@{\extracolsep{\fill}}l>{\fontfamily{zi4}\selectfont}l@{}}
    \toprule
    Kernel & \normalfont Task ID \\
    \midrule
    Kimi Delta Attention forward~\citep{kimiteam2025kimilinear}  & kda\_forward \\
    Kimi Delta Attention backward~\citep{kimiteam2025kimilinear} & kda\_backward \\
    Gated DeltaNet-2 backward~\citep{hatamizadeh2026gdn2}        & gdn2\_backward \\
    Sparse MLA prefill~\citep{flashmla2025}                     & sparse\_mla\_prefill\_h64\_d512 \\
    Sparse MLA decode~\citep{flashmla2025}                      & mixed\_mla\_decode\_h64\_d512\_k8128\_k4512 \\
    \bottomrule
  \end{tabular*}
\end{table}

\paragraph{Machine learning engineering: HMA.}

HMA~\citep{li2026hma} applies Flame-Chase to Kaggle-style tasks. With Claude Opus~5 and GPT-5.6-Sol, it
reaches a 78.2\% any-medal rate on MLE-bench~\citep{chan2025mlebench} in 6 hours per task
(\xref{Table}{tab:mlebench}). Every configuration beats or matches its stronger standalone model.

\paragraph{HPA on the 4D Kakeya theorem.}
HPA averaged 40.5 concurrent agent sessions and peaked at 141
(\xref{Figure}{fig:kakeya-concurrency}). By hour 17.3, HPA had verified 95\% of the
241 lemmas it would ultimately accept. A few unresolved dependencies dominated the
remaining 23.3 hours, leaving fewer independent tasks for additional agents.

\begin{figure}[!ht]
  \centering
  \includegraphics[width=\linewidth]{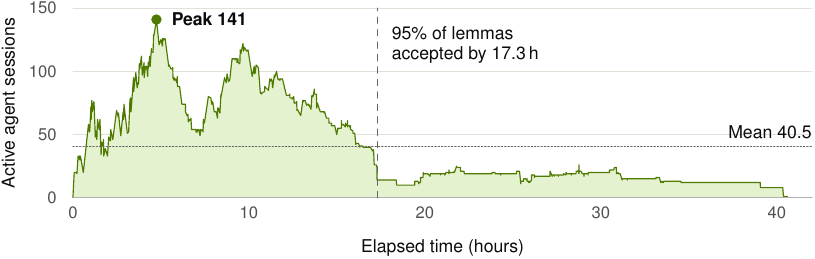}
  \caption{\textbf{Concurrent agent sessions during the 4D Kakeya proof.}
  HPA completed 1,643 agent-hours of work in 40.6 hours.
  Data from HPA~\citep{humanfia2026prover}.}
  \label{fig:kakeya-concurrency}
\end{figure}

\section{Take-Home Scores}
\label{app:ladder}

\xref{Table}{tab:ladder} gives the scores plotted in \xref{Figure}{fig:ladder}.

\begin{table}[!ht]
  \centering
  \caption{\textbf{Best clock cycles on Anthropic's performance take-home} (data for
  \xref{Figure}{fig:ladder}).}
  \label{tab:ladder}
  \small
  \begin{tabular}{@{}llr@{}}
    \toprule
    Level & System & Cycles \\
    \midrule
    Model & DeepSeek-V4-Pro (best API) & 2,401 \\
    Session & GPT-5.3-Codex & 1,711 \\
    Reference & Interview bar: Claude Opus 4.5, 11.5\,h & 1,487 \\
    \texttt{/goal} & Codex \texttt{/goal} + GPT-5.5 & 1,311 \\
    Flow & Flame-Chase, GPT-5.4 + Opus 4.6 & 1,250 \\
    Flow & Flame-Chase, GPT-5.5 + Opus 4.7 & 1,001 \\
    Flow & Flame-Chase, GPT-5.5 + Opus 4.8 & 994 \\
    Flow & Flame-Chase, GPT-5.6-Sol + Fable 5 & 979 \\
    Flow & \texttt{tree-v3-r1} (Oct.~9, 2026) & 864 \\
    \bottomrule
  \end{tabular}
\end{table}

\section{Software Bugs Found by HFA}
\label{app:hfa}

\noindent\begin{minipage}{\linewidth}
  \captionsetup{type=table}
  \centering
  \caption{\textbf{HFA bug reports (Nov.~16--Dec.~1, 2026), one per PR.} As of Dec.~18,
  22 PRs were merged, 3 closed without merging (\textdagger), and 2 open (*). Data from HFA~\citep{bian2026formal}.}
  \label{tab:hfa-bugs}
  \small
  \newcommand{\hfapr}[2]{\href{https://github.com/#1/pull/#2}{\##2}}
  \begin{tabularx}{\linewidth}{@{}lr>{\raggedright\arraybackslash}X@{}}
    \toprule
    Project & PR & Reported behavior \\
    \midrule
    Model-Optimizer & *\,\hfapr{NVIDIA/Model-Optimizer}{3665} & The NVFP4 decoder accessed data beyond the end of a tensor. \\
    & *\,\hfapr{NVIDIA/Model-Optimizer}{3667} & INT4 and NF4 kernels ran on the wrong CUDA stream. \\
    TensorRT-LLM & \hfapr{NVIDIA/TensorRT-LLM}{23105} & Some queued requests received no reply after cancellation. \\
    cuDF Spark & \hfapr{NVIDIA/cudf-spark}{17318} & Retrying a window query dropped rows from a split batch. \\
    & \hfapr{NVIDIA/cudf-spark}{17319} & An outer join closed its match tracker before a retry. \\
    stdexec & \hfapr{NVIDIA/stdexec}{2534} & Reassigning a future freed state still in use. \\
    & \hfapr{NVIDIA/stdexec}{2535} & Cancelling a future could access freed state. \\
    & \hfapr{NVIDIA/stdexec}{2536} & Task completion could race with result writes or cleanup. \\
    SGLang & \hfapr{sgl-project/sglang}{54224} & MiMo-ASR rejected audio prompts supplied as token IDs. \\
    & \hfapr{sgl-project/sglang}{54241} & Batching audio clips of different lengths crashed Gemma 3n. \\
    & \hfapr{sgl-project/sglang}{54242} & CPU normalization overwrote rows outside the input view. \\
    FoundationDB & \hfapr{apple/foundationdb}{14679} & Large key offsets caused integer overflow. \\
    & \hfapr{apple/foundationdb}{14687} & Streaming range reads missed conflicts with concurrent writes. \\
    MLX & \hfapr{ml-explore/mlx}{4981} & Compiled code reused an obsolete tensor shape. \\
    & \hfapr{ml-explore/mlx}{4997} & Block updates in \texttt{scatter\_add} produced incorrect gradients. \\
    pgvector & \textdagger\,\hfapr{pgvector/pgvector}{1074} & The HNSW index grew despite a constant row count. \\
    & \textdagger\,\hfapr{pgvector/pgvector}{1076} & A zero cluster center broke cosine index construction. \\
    SeaweedFS & \hfapr{seaweedfs/seaweedfs}{13083} & Delayed updates could restore a released lock. \\
    & \hfapr{seaweedfs/seaweedfs}{13168} & A queue could accept data after its input closed. \\
    & \hfapr{seaweedfs/seaweedfs}{13175} & 32-bit systems could read file chunks in the wrong order. \\
    & \hfapr{seaweedfs/seaweedfs}{13182} & Reads past the end of a file could return a negative byte count. \\
    & \hfapr{seaweedfs/seaweedfs}{13183} & Buffer reuse corrupted queued messages. \\
    & \hfapr{seaweedfs/seaweedfs}{13184} & Assembling multipart uploads could change file contents. \\
    & \hfapr{seaweedfs/seaweedfs}{13185} & Capacity changes could crash volume placement. \\
    redb & \textdagger\,\hfapr{cberner/redb}{1706} & Growing values could leave a full database page unsplit. \\
    turso & \hfapr{tursodatabase/turso}{12453} & Row ID conflicts inherited the wrong primary key policy. \\
    & \hfapr{tursodatabase/turso}{12454} & The optimizer misread string literals in constant conditions. \\
    \bottomrule
  \end{tabularx}
\end{minipage}

\section{A Flow Without a Language: The RLAR Flow}
\label{sec:humanize1}

The original Humanize plugin~\citep{liu2026humanize} hardcoded the Ralph Loop with Agent Review (RLAR)
in Claude Code, with Codex as the reviewer. A human approves a plan contract with acceptance criteria; a
builder implements it across iterations; an independent reviewer from another vendor inspects only the
repository (not the builder's chain of thought) and alone can declare completion. Deterministic hooks route
turns between the two roles. Over 108 days, the plugin saw 68 releases, 1,468 GitHub stars, and 118 public
postmortems.

The original RLAR Flow exposed two structural limits.

\textbf{Glue code.} State lived in ad-hoc files and control flow lived in shell scripts. A stop hook invoked
Codex, parsed its JSON with \texttt{jq}, and assembled the next prompt. The plugin swelled to 118 files---5
commands, 14 hooks, 22 scripts, and 64 prompt templates, including a 1,541-line setup script and a
2,221-line stop hook. Editing the workflow meant editing shell plumbing; composing two flows was impossible.
Roles were also welded to vendors (Claude Code as builder, Codex as reviewer), preventing controlled
comparisons across models.

\textbf{One shape.} The RLAR Flow solves \emph{constraint satisfaction}: implement every requirement, pass tests and
lint, and stop. GPU kernels and contests are \emph{optimization}: the first valid solution is only a
starting point, and stopping there wastes the budget. Different models also fail differently on optimization:
Claude Code with Fable~5 favors bold rewrites that risk regressions, whereas Codex with GPT-5.6-Sol tunes
conservatively and stalls in local optima. Different jobs require different flows, and paying a hundred
files of glue per flow does not scale.

Two empirical findings in \secref{sec:science} reinforce these lessons. First, long single sessions exhibit
\emph{long-horizon deceleration}: per-response output and marginal gains decay over hours, so context resets
must be triggered from outside the agent. Second, bespoke harnesses tuned to older models suffer from
\emph{harness staleness}, losing ground or regressing as native CLIs and base models improve. Together, they
point to one architecture: treat native coding-agent CLIs as black-box cognitive procedures and express
cross-session coordination as a short, binding-independent program.

\end{document}